\documentclass[12pt]{article}
\usepackage[T1]{fontenc}
\usepackage[utf8]{inputenc}
\usepackage{lmodern}
\usepackage[margin=1in]{geometry}
\usepackage{amsmath,amssymb,amsthm}
\usepackage{graphicx,booktabs,setspace,microtype,url}
\usepackage[round,authoryear]{natbib}
\usepackage[hidelinks]{hyperref}
\newtheorem{proposition}{Proposition}
\newtheorem{corollary}{Corollary}
\title{Algorithmic Pricing When\\ Customers Face Switching Costs}
\author{Jiawei Chen\thanks{University of California, Irvine. Email: jiaweic@uci.edu.}
\and Saad Andalib Syed Shah\thanks{Wenzhou-Kean University. Email: ssaadand@wku.edu.cn.}
\and Chen Zhang\thanks{University of California, Irvine. Email: chenz8@uci.edu.}}
\date{December 2026}
\begin{document}
\maketitle
\begin{abstract}
\noindent We study algorithmic pricing when customers face switching costs and show that the two standard tests for algorithmic collusion fail. Static Nash prices exceed competitive (Markov perfect) prices, so the static benchmark hides overcharges, and the reaction to undercutting that is usually read as punishment also occurs under competition. A simple correction based on the persistence of customers gives a lower bound for the competitive price. In the U.S.\ retail deposit market, the static margin is about six times the corrected one, which is close to the margin in a full dynamic model. In simulations, Q-learning algorithms and deep Q-networks overcharge when they learn together, but not against a competitive rival. The overcharge is smaller when switching costs are higher. As a result, if AI agents eliminate switching costs in our baseline duopoly, prices fall under competition but stay the same or rise when algorithms set them.


\end{abstract}
\clearpage
\section{Introduction}

Firms increasingly delegate pricing to algorithms \citep{adams2026}. How can one tell whether these algorithms have learned to collude? The usual approach compares their prices with the static Nash price and asks whether a rival punishes a price cut. This paper shows that both tests fail when customers face switching costs, as they do in industries such as banking, insurance and telecommunications. The static benchmark hides overcharges, and the response that is read as punishment also occurs under competition.

The two tests were developed for markets without switching costs. In a well-known experiment, \citet{calvano2020} let two Q-learning algorithms compete in a repeated pricing game and find that they settle well above the competitive price. Most subsequent work shares an important feature of that environment, namely that today's sales have no effect on tomorrow's demand. The competitive benchmark is then the Nash equilibrium of a one-shot game, and a rival's price cut after a deviation has an obvious interpretation as punishment.

Many markets are not like this. Changing one's bank, insurer or phone company takes time and effort, so a customer won today is likely to buy again tomorrow. Retail deposits are a leading example. Only 5-15\% of U.S.\ depositors open a new account in a year, and banks trade off investing in new depositors against harvesting existing ones \citep{egan2025}. AI is now entering such markets from both sides. Vendors offer banks software that optimizes deposit rates, and consumers are being offered AI agents that compare products and move their money for them.\footnote{On the supply side see, for example, Curinos, ``Retail Deposit Optimizer,'' \url{https://curinos.com/retail-deposit-optimizer/}. U.S.\ banks have used software that processes customer data and competitors' rates to help set deposit rates for more than a decade (Penny Crosman, ``How Banks Are Using Big Data to Set Deposit Rates,'' American Banker, September 4, 2014). On the demand side see PYMNTS, ``AI Agents Wake Up \$1.6 Trillion in Sleepy Bank Deposits,'' October 8, 2026, \url{https://www.pymnts.com/news/artificial-intelligence/2026/ai-agents-wake-up-1-6-trillion-in-sleepy-bank-deposits/} (both accessed December 26, 2026), and \citet{lenz2026}.}

We add switching costs to the logit duopoly of \citet{calvano2020}, so that each firm's customer base becomes a state variable, and ask three questions. How should competitive prices be measured? Do algorithms still charge more than competitive prices, and why? And what happens to prices when AI agents make it easier for consumers to switch?

The first set of results is theoretical. When customers face switching costs, the natural competitive benchmark is the Markov perfect equilibrium (MPE) of the dynamic game, in which firms weigh current profit against the future value of customers. We characterize this equilibrium analytically for small switching costs and numerically for larger ones, and show that both of the standard tests for algorithmic collusion fail. First, static Nash prices lie \emph{above} competitive prices, because static reasoning ignores the incentive to invest in customers. Algorithms can therefore overcharge and still pass the test. Second, a rival cuts its price after being undercut, and then gradually raises it again, \emph{even in the competitive equilibrium}. Having lost customers, it has more reason to compete for new ones. The pattern usually read as punishment thus appears without any collusion. We also propose a simple correction of the static benchmark that, in its simplest form, uses one additional number, the persistence of customers. The corrected price is a lower bound for the competitive price, so that together with the static price it brackets the competitive price. All of these results hold whether customers are myopic or forward-looking.

The second set of results comes from simulations with tabular Q-learning, the standard algorithm in this literature, and with deep Q-learning. When two algorithms compete, they charge more than the competitive price, but this overcharge shrinks as switching costs grow. It is about 17\% for Q-learning and 7\% for deep Q-learning without switching costs, and between 3\% and 9\% when about 11\% of customers switch per period, a rate in the range observed for bank deposits. The static benchmark hides much of this. When switching costs are high, the average algorithmic price is \emph{below} the static Nash price, and most sessions with an overcharge would be judged competitive. This includes many sessions that look like successful collusion. With slower learning, 26 of 40 sessions pass the static test although prices are 8.5\% too high on average and neither firm could gain even 1\% by deviating from its strategy. With three firms the static benchmark errs even more. It exceeds the competitive price by 17\%, compared with 10\% in the duopoly at the same rate of switching.

The overcharge does not arise because the algorithms fail to understand the dynamics. A single algorithm trained against a rival that plays the competitive strategy learns to price close to the competitive level. The overcharge appears only when two algorithms learn together. Their strategies also depend on past prices. If we change the past prices that an algorithm observes and hold the customer base fixed, it responds to a rival's price cut by cutting its own price, which a competitive strategy would not do. For algorithms that learn slowly, we also show that this reaction makes undercutting less profitable. The decline of the overcharge is what the theory of collusion predicts, because switching costs soften the punishment. In our setting the future loss that deters a deviation falls by more than half over the range of switching costs we study.

The third result follows from the second and concerns AI on the consumers' side. Suppose that AI agents eliminate switching costs in a market where these costs are high. If firms compete, the price falls by 3.7\% and consumers gain twice, from easier switching and from lower prices. If prices are set by algorithms, the same change makes high prices easier to sustain, and consumers do not receive the second gain. The price stays the same with deep Q-learning and rises by 3.6-9.5\% with tabular Q-learning. Consumers obtain 70\% of the competitive gain in the first case and at most 37\% in the second. In every variant of the duopoly that we examine, consumers gain less from easier switching when algorithms set prices than when firms compete. In this sense AI on one side of the market can undo benefits of AI on the other. With three firms consumers lose less, and obtain 66-89\% of the competitive gain.

Finally, we apply the results to retail deposits, using the estimates of \citet{egan2025}. The static benchmark implies a competitive margin of 421 to 512 basis points, several times the margins that banks earn, and would therefore hardly ever detect an overcharge. The corrected benchmark gives 70 to 79 basis points, close to the 68 basis points obtained from their full dynamic model. We then let algorithms compete in a market with three banks that is based on the same estimates. As long as depositors are inactive, competing banks earn margins of 110 basis points, and algorithms add little. When AI agents shop on behalf of all depositors, the competitive margin falls to 39 basis points, but algorithms keep it 21\% to 45\% higher.

Our analysis builds on two insights from the literature. Small switching costs can lower prices \citep{dube2009,cabral2016}, and they can make collusion harder to sustain \citep{padilla1995}. We show what these forces imply for detecting algorithmic collusion. First, the two standard tests fail, and the static benchmark errs toward acquittal. Second, the error can be large, a factor of about six in retail deposits, but a correction that needs one additional number removes most of it there. Third, theory leaves open what learning algorithms will do in such markets. We find that a single algorithm learns the value of a customer and prices close to the competitive level in our baseline market, yet two algorithms that learn together overcharge.

The paper contributes to three literatures. The first is the work on autonomous algorithmic collusion that follows \citet{calvano2020}, including \citet{klein2021}, \citet{calvano2021,calvano2023}, \citet{asker2022,asker2024}, \citet{abadalambin2023}, \citet{banchio2023}, \citet{johnson2023}, \citet{possnig2023}, \citet{abada2024}, \citet{ballestero2026}, \citet{deng2026} and \citet{frick2026}; \citet{abada2024survey} provide a survey. \citet{assad2024} present evidence from gasoline retailing, and \citet{brown2023} and \citet{harrington2022} study other channels through which pricing algorithms can raise prices. Several papers question whether high algorithmic prices reflect collusion. \citet{calvano2023} distinguish genuine from spurious collusion, and \citet{epivent2024} and \citet{moraes2026} show that the apparent punishments follow price increases as well as cuts. \citet{pandey2026} show that prices that reveal private information can be mistaken for collusion. Our results add a reason that lies in the market rather than in the algorithm. When demand is dynamic, the static benchmark and the response to a deviation mislead even if the algorithms are perfectly understood. \citet{mackay2019} make the related point that static demand models misjudge mergers when consumers have inertia. \citet{klein2021} also uses a Markov perfect benchmark, in a game where the state is the rival's current price and customers have no memory. The closest environment is that of \citet{pieroth2025}, who let deep reinforcement learning algorithms compete for a sluggish customer base in a four-period game and study predation. They do not consider collusion, vary the degree of inertia, or compare outcomes with a Markov perfect equilibrium. \citet{friedrich2025} study algorithmic collusion in markets where firms sell a fixed inventory before a deadline, so that sales today affect what can be sold tomorrow, but customers are not tied to a firm. We are not aware of other work on algorithmic collusion with switching costs.

The second literature is on competition with switching costs \citep{klemperer1987,beggs1992,klemperer1995,farrell2007}. A central question there is whether switching costs raise or lower prices \citep{dube2009,rhodes2014,ariegrieco2014,fabra2015,cabral2016,chen2016,chen2018}. Related work studies ways to reduce the switching costs that consumers bear, for example when firms pay new customers to switch \citep{chen1997,chensacks2026} or when policy requires number portability \citep{chenshahzhu2026}. AI agents are a new way to do so. \citet{padilla1995}, \citet{anderson2004} and \citet{bos2017} study tacit collusion in markets with switching costs, and \citet{fourberg2023} finds in a laboratory experiment that switching costs make markets less tacitly collusive. We show that the effect of switching costs on prices depends on who sets them. Competitive prices are U-shaped in the switching cost, whereas in most of our simulations algorithmic prices are highest when switching is free.

Third, the paper relates to emerging work on AI agents that act for consumers, and to the policy debate about them \citep{bundeskartellamt2026}. That debate has focused largely on whether agents will steer consumers or be steered. Our results point to an indirect effect that operates through the pricing side of the market.

The paper proceeds as follows. Section~\ref{sec:model} presents the model and the benchmarks, and Section~\ref{sec:theory} characterizes competition. Section~\ref{sec:algo} describes the algorithms, and Section~\ref{sec:results} presents the main results. Section~\ref{sec:agents} introduces consumers' AI agents, Section~\ref{sec:deposits} applies the results to retail deposits, and Section~\ref{sec:robust} examines robustness. Section~\ref{sec:policy} discusses implications for competition policy, and Section~\ref{sec:conclusion} concludes.

\section{Model and benchmarks}\label{sec:model}

\subsection{Demand and the customer base}

Two firms, $i=1,2$, sell differentiated products at constant marginal cost $c$ over an infinite horizon. There is a unit mass of customers. Each customer is \emph{attached} to the firm from which she last bought. In each period a customer attached to firm $i$ obtains utility
\begin{equation}
u_{ij}=a-p_j-s\,\mathbf{1}\{j\neq i\}+\mu\varepsilon_{j},\qquad j=1,2,\qquad u_{i0}=\mu\varepsilon_{0},
\end{equation}
where $p_j$ is firm $j$'s price, $s\ge 0$ is the switching cost, $\mu>0$ measures horizontal differentiation, and the $\varepsilon$'s are i.i.d.\ type I extreme value. A customer attached to $i$ therefore buys from $j$ with probability
\begin{equation}
P_{ij}=\frac{\exp\{(a-p_j-s\mathbf{1}\{j\neq i\})/\mu\}}{1+\sum_{k}\exp\{(a-p_k-s\mathbf{1}\{k\neq i\})/\mu\}} .
\end{equation}
Customers who choose the outside option remain attached to their last supplier.

In the baseline, customers compare the current utilities of the available options, as in \citet{dube2009} and in the baseline model of \citet{egan2025}. When $s=0$ this is without loss of generality. A customer who can choose anew at no cost in every period has no reason to look ahead, so myopic and forward-looking customers behave in the same way. When $s>0$ the two can differ, because the firm chosen today is the firm to which the customer will be attached tomorrow. The myopic case is the natural starting point for markets such as retail banking, in which many customers rarely reconsider their supplier. It also isolates the dynamic incentives of firms, which are the subject of this paper. Section~\ref{sec:forward} introduces customers who look ahead and shows that the theoretical results carry over.

Let $b\in[0,1]$ denote the share of customers attached to firm 1. Demands are $D_1=bP_{11}+(1-b)P_{21}$ and $D_2=bP_{12}+(1-b)P_{22}$, and the expected base at the start of the next period is
\begin{equation}\label{eq:law}
\beta(b,p_1,p_2)=b\,(1-P_{12})+(1-b)\,P_{21}.
\end{equation}
The base lives on the grid $\{0,\tfrac{1}{K-1},\dots,1\}$. Next period's base is drawn from the three grid points around $\beta(b,p_1,p_2)$ with quadratic B-spline weights. The draw has mean $\beta$ away from the edges of the grid. The small amount of noise this introduces can be read as sampling variation in who switches. It also makes continuation values continuously differentiable in prices, which matters for the existence and computation of pure-strategy equilibria.

When $s=0$ the base is payoff-irrelevant and the stage game is exactly the logit duopoly of \citet{calvano2020}.

\subsection{Three benchmarks}

We compare algorithmic prices with three benchmarks, all solved on the same customer-base process that the algorithms face.

\emph{Static Nash.} Given $b$, each firm maximizes its current profit $\pi_i=(p_i-c)D_i$. This is the standard benchmark in the literature, and it is also what an analyst obtains by combining an estimated demand system with static first-order conditions. We write $p^S$ and $\pi^S$ for the resulting long-run average price and profit.

\emph{Markov perfect equilibrium (MPE).} Each firm maximizes discounted profit with discount factor $\delta$, using strategies that depend only on the payoff-relevant state $b$ \citep{maskin2001}. The value of firm 1 satisfies
\begin{equation}\label{eq:bellman}
V(b)=\max_{p_1}\;(p_1-c)D_1(b,p_1,p_2(b))+\delta\,\mathbb{E}\big[V(b')\mid \beta(b,p_1,p_2(b))\big],
\end{equation}
and the equilibrium is symmetric, $p_2(b)=p_1(1-b)$. The MPE is the natural competitive benchmark because it excludes, by construction, strategies that condition on past prices, and with them the rewards and punishments that define collusion \citep{abada2024survey}. Its long-run averages are $p^M$ and $\pi^M$.

\emph{Joint profit maximum.} A single owner sets both prices to maximize total discounted profit, with averages $p^J$ and $\pi^J$.

\subsection{Parameters}

We keep the parameters of \citet{calvano2020}: $a=2$, $c=1$, $\mu=0.25$ and $\delta=0.95$. The switching cost $s$ ranges from 0 to 0.6, or from 0 to $2.4\mu$. A convenient way to interpret $s$ is through the share of customers who change supplier in a period. In the MPE this share falls from 47\% at $s=0$ to 22\% at $s=0.3$ and 11\% at $s=0.5$. For comparison, \citet{egan2025} report that only 5-15\% of U.S.\ bank depositors open a new account in a year. In the model, switching shares of 15\%, 11\% and 8\% arise at $s=0.4$, $0.5$ and $0.6$, so the upper half of the range describes markets in which customers switch about as rarely as in retail deposits. Low turnover could also reflect lasting preferences for one supplier, but \citet{egan2025} argue that frictions explain the patterns in their account data better.

\section{Competition with switching costs}\label{sec:theory}

This section shows analytically why the static benchmark and the standard diagnostic for collusion both fail once customers face switching costs. Let $p^N$ denote the static Nash price at $s=0$, $q$ the corresponding market share of each firm, and $q_0=1-2q$ the share of the outside option. The first-order condition is $(p^N-c)(1-q)=\mu$. Define
\begin{equation}\label{eq:psi}
\psi=\frac{q}{(1-q)(1-\delta q_0)+q^2}>0 .
\end{equation}

\begin{proposition}\label{prop:level}
Suppose $q>1/[2(K-1)]$. For all but finitely many $\delta\in(0,1)$ there is an $\bar s>0$ such that for $s\in[0,\bar s)$ the game has a symmetric Markov perfect equilibrium that is continuous in $s$ and equals $p^N$ at $s=0$, and it is locally unique among symmetric equilibria. In this equilibrium
\begin{align}
p(b;s)&=p^N+s\Big[\Lambda^M+\psi\big(b-\tfrac12\big)\Big]+o(s), & V(b)&=\bar V(s)+s\,\psi\big(b-\tfrac12\big)+o(s),\label{eq:policy}\\
p^M(s)&=p^N+s\Lambda^M+o(s), & p^S(s)&=p^N+s\Lambda^S+o(s),
\end{align}
where
\begin{equation}\label{eq:lambda}
\Lambda^S=-\frac{q\,q_0}{2(1-q-q^2)}<0,\qquad \Lambda^M=\Lambda^S-\frac{\delta\,\psi\,(1-q)}{2(1-q-q^2)}<\Lambda^S ,
\end{equation}
and $\bar V(s)$ does not depend on $b$.
\end{proposition}

A firm with a larger base charges more ($\psi>0$) because attached customers are less price-sensitive, which is the harvesting motive. But a customer won today is worth $\psi s$ tomorrow, so both firms also invest in market share. In a symmetric market the harvesting effects on the average price offset one another to first order, and what remains is investment. Average prices therefore fall with the switching cost. This is in line with \citet{dube2009}, \citet{cabral2016} and \citet{ariegrieco2014}, who show that small switching costs can intensify competition. The proposition gives a closed form for logit demand with an outside option and compares the competitive price with the static benchmark.

\begin{corollary}\label{cor:gap}
For small $s>0$, the static benchmark exceeds the competitive price by
\begin{equation}
p^S(s)-p^M(s)=\frac{\delta\,\psi\,(1-q)}{2(1-q-q^2)}\,s+o(s)>0 .
\end{equation}
Any average price in $(p^M(s),p^S(s)]$ is above the competitive level but passes the static test.
\end{corollary}

The gap increases with the firms' discount factor and disappears when firms care only about current profit. It is the value of future customers, which static first-order conditions attribute to costs or to market power.

The second result concerns the diagnostic that \citet{calvano2020} introduced and that has become standard: force one firm to undercut for one period and ask whether the rival responds with a price cut that is later reversed.

\begin{proposition}\label{prop:response}
In the equilibrium of Proposition~\ref{prop:level}, suppose that $K$ is odd and $b=\tfrac12$, and that firm 1 cuts its price by $\eta>0$ for one period and then returns to its equilibrium strategy. Relative to the path without the cut, the expected price of firm 2 changes by
\begin{equation}\label{eq:response}
\Delta p_{2,t}=-\,s\,\psi\,\Delta b(\eta)\,q_0^{\,t-1}+o(s),\qquad t=1,2,\dots,
\end{equation}
where $\Delta b(\eta)=\tfrac12\,[q_1(p^N-\eta,p^N)-q_2(p^N-\eta,p^N)]>0$ is the share of customers that the cut moves to firm 1, evaluated at $s=0$, and $\eta$ is such that $\Delta b(\eta)\le\tfrac12-\tfrac{1}{2(K-1)}$.
\end{proposition}

The rival cuts its price as soon as it can, and prices then return gradually to their initial level. This is the shape that the literature reads as punishment and forgiveness, but here it comes from competition alone. Having lost customers, the rival has less to harvest and more to gain from investing, so it prices more aggressively until its base recovers. \citet{epivent2024} and \citet{moraes2026} show that the response of Q-learning algorithms to a price cut need not reveal a punishment strategy, because similar responses follow price increases. Proposition~\ref{prop:response} makes a different point. When customers face switching costs, the response is present in the competitive equilibrium itself. The sign of the response alone therefore does not point to collusion. Its size can be informative, but only in comparison with the response that competition predicts.

\subsection{Beyond small switching costs}

\begin{figure}[t]
\centering
\includegraphics[width=\textwidth]{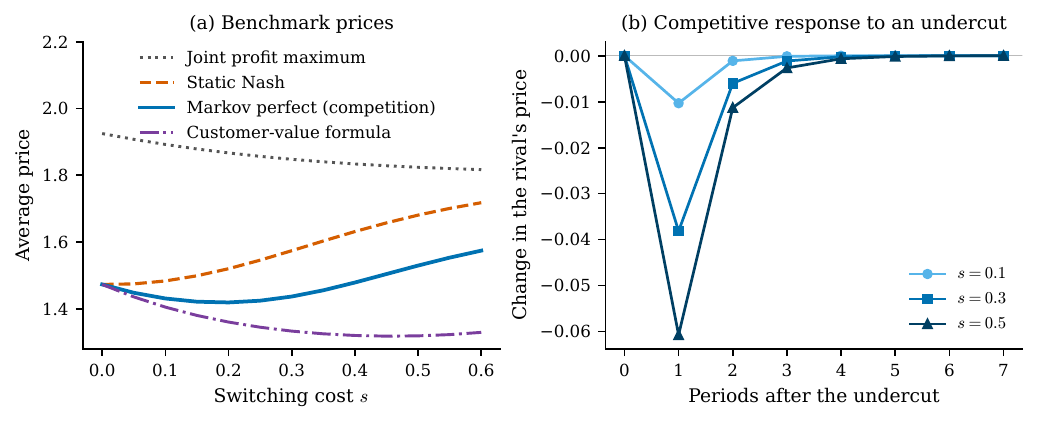}
\caption{Competitive benchmarks. Panel (a): long-run average prices in the Markov perfect equilibrium, in static Nash equilibrium, and under joint profit maximization, and the price given by the customer-value formula \eqref{eq:margin}. Panel (b): expected change in the rival's price in the Markov perfect equilibrium after firm 1 cuts its price by 0.15 in period 0 only.}
\label{fig:bench}
\end{figure}

For larger $s$ we solve the model numerically. Appendix~\ref{app:numerics} describes the algorithm. It converges for every parameter combination reported in the paper, checks best responses globally, and reaches the same average prices from different starting points. Figure~\ref{fig:bench}(a) shows the three benchmarks. The competitive price is U-shaped in the switching cost. It falls from 1.473 at $s=0$ to 1.419 at $s=0.2$ as investment dominates, and then rises to 1.574 at $s=0.6$ as harvesting takes over. The initial decline is in line with \citet{dube2009} and with \citet{chen2016}, who finds that switching costs lower prices when consumers have a viable outside option and network effects are modest. The static Nash price, by contrast, rises almost throughout, from 1.473 to 1.718. The joint profit-maximizing price falls, because switching costs reduce the value of the inside goods. As a result, the range of prices between competition and joint profit maximization narrows, from 0.45 at $s=0$ to 0.24 at $s=0.6$, and the static benchmark takes up a growing part of it: 33\% at $s=0.3$ and 51\% at $s=0.5$. Figure~\ref{fig:bench}(b) shows that the competitive response to an undercut also grows with $s$. After a one-period cut of 0.15, the rival lowers its price by 0.010 at $s=0.1$, 0.038 at $s=0.3$ and 0.061 at $s=0.5$.

\subsection{A simple correction}\label{sec:correction}

The static benchmark fails because it treats a customer as a single sale. This suggests a simple correction. Suppose that a firm's rivals keep their prices constant, that the customer base equals its expected value, and that the market is in a symmetric steady state. A customer won today raises the firm's profit in the next period by its margin $m=p-c$ times $\partial D/\partial b$, the difference between the demand of a customer who is attached to the firm and one who is not. She raises it in later periods to the extent that she is still attached, which happens at rate $\partial\beta/\partial b$. The value of an additional customer is therefore $m\,\frac{\partial D/\partial b}{1-\delta\,\partial\beta/\partial b}$. Adding this value to the static first-order condition gives the margin
\begin{equation}\label{eq:margin}
m^V=\frac{D}{\left|\dfrac{\partial D}{\partial p}\right|+\delta\left|\dfrac{\partial\beta}{\partial p}\right|\dfrac{\partial D/\partial b}{1-\delta\,\partial\beta/\partial b}} .
\end{equation}
We define the \emph{customer-value price} $p^V$ as the price that satisfies this condition when both firms charge it and have equal customer bases. It takes a particularly simple form in markets where every customer buys in every period. Then the base in the next period consists of today's buyers, so $\beta=D$, and
\begin{equation}\label{eq:simple}
m^V=(1-\delta r)\,\frac{D}{\left|\partial D/\partial p\right|},\qquad r=\frac{\partial D}{\partial b}.
\end{equation}
The static margin has to be multiplied by $1-\delta r$. Here $r$ measures persistence. It is the difference between the probabilities that an attached and an unattached customer buy from the firm. Nothing in \eqref{eq:margin} depends on the number of firms, or on whether customers stay because of switching costs or because of inattention. What matters is that they stay \emph{because} they bought before. Lasting differences in preferences also keep turnover low, but they give a firm no reason to invest in customers. Empirical work therefore has to separate the two \citep{dube2010}. If all observed persistence is attributed to past purchases, $r$ is overstated and, for a given static margin, $m^V$ is too low. The customer-value price is then still a lower bound for the competitive price, but a looser one.

The formula leaves out the reaction of rivals. By Proposition~\ref{prop:level}, a firm that wins customers faces a more aggressive rival. This makes customers less valuable than \eqref{eq:margin} assumes, so the formula overstates how low competitive prices are.

\begin{proposition}\label{prop:bracket}
Under the conditions of Proposition~\ref{prop:level}, the customer-value price satisfies $p^V(s)=p^N+s\Lambda^V+o(s)$ with
\begin{equation}
\Lambda^V=\Lambda^S-\frac{\delta\,\psi^V(1-q)}{2(1-q-q^2)},\qquad \psi^V=\frac{q}{(1-q)(1-\delta q_0)}>\psi .
\end{equation}
Hence $p^V(s)<p^M(s)<p^S(s)$ for small $s>0$.
\end{proposition}

The two simple benchmarks thus bracket the competitive price. A price above $p^S$ is above the competitive level, and a price below $p^V$ is not. Figure~\ref{fig:bench}(a) shows that the bracket also holds for large switching costs, although it becomes wide. At $s=0.5$ it runs from 1.319 to 1.681, with the competitive price of 1.529 in between. The formula shows how much the static benchmark can miss, and it is most useful in markets with many firms, where the MPE is hard to compute. Section~\ref{sec:deposits} applies it to retail deposits.

\citet{mackay2019} make a related point about merger analysis. They show that static demand models attribute dynamic incentives to the elasticity of demand, and find that this overstates the price effects of mergers. They also estimate that about 60\% of consumers in retail gasoline become attached to a brand. This is the industry in which \citet{assad2024} document the effects of pricing algorithms, so consumer inertia matters even in markets that are usually thought of as static.

\subsection{Forward-looking customers}\label{sec:forward}

Would the results be different if customers looked ahead? Suppose that customers discount future utility by a factor $\delta_c\in[0,1)$ and have rational expectations about prices and the customer base. A customer who chooses a supplier now also considers to which firm she wants to be attached in the next period. Let $W(b)$ denote the difference between the value of being attached to firm 1 and the value of being attached to firm 2 when the base is $b$. A customer of firm 1 who switches gives up $\delta_c\,\mathbb{E}[W(b')]$ in addition to the switching cost, and a customer of firm 2 who switches gains this amount. The two groups thus behave like myopic customers with switching costs $s+\delta_c\mathbb{E}[W(b')]$ and $s-\delta_c\mathbb{E}[W(b')]$, and $W$ satisfies
\begin{equation}\label{eq:W}
W(b)=\delta_c\,\mathbb{E}[W(b')]+\mu\ln\frac{1+e^{(a-p_1)/\mu}+e^{(a-p_2-s-\delta_c\mathbb{E}[W(b')])/\mu}}{1+e^{(a-p_2)/\mu}+e^{(a-p_1-s+\delta_c\mathbb{E}[W(b')])/\mu}} .
\end{equation}

\begin{proposition}\label{prop:forward}
Propositions~\ref{prop:level}-\ref{prop:bracket} and Corollary~\ref{cor:gap} hold for every customer discount factor $\delta_c\in[0,1)$, with the same coefficients.
\end{proposition}

The reason is simple. Being attached to one firm rather than the other is valuable only because it saves the switching cost when the customer later prefers that firm. Customers of the two firms save the same amount and do so equally often if the two firms charge the same price. Any difference in value therefore requires a difference in prices, and by Proposition~\ref{prop:level} this difference is itself proportional to $s$. The value at stake is thus of order $s^2$ (equation \eqref{eq:W2} in Appendix~\ref{app:proofs}), and it does not affect the comparison of the benchmarks or the response to an undercut when switching costs are small.

When switching costs are large, looking ahead does matter. Customers know that the larger firm will charge more, so a price cut attracts fewer of them, and competition is softer \citep{farrell2007}. We solve the model again with $\delta_c=0.95$, the discount factor of the firms. At $s=0.5$ the competitive price is 1.606, compared with 1.529 when customers are myopic. The comparison with the static benchmark is qualitatively the same. The static price exceeds the competitive price at every positive switching cost, by 6.6\% at $s=0.3$ and 5.8\% at $s=0.5$, compared with 9.6\% and 9.9\% with myopic customers, and the customer-value price remains below the competitive price. A competitive rival still responds to an undercut by lowering its price, by 0.025 at $s=0.3$ and 0.021 at $s=0.5$. Both standard tests therefore remain unreliable when customers look ahead.

\section{Pricing algorithms}\label{sec:algo}

\subsection{Q-learning}

Each firm delegates pricing to a Q-learning algorithm \citep{watkins1992}, the workhorse of this literature. The algorithm knows neither the demand system nor the rival's strategy, nor even that it has a rival. It keeps a table $Q_i(z,p)$ with an estimate of the discounted profit from charging price $p$ in observed state $z$. After each period it updates the entry for the price it charged,
\begin{equation}\label{eq:q}
Q_i(z,p)\leftarrow(1-\alpha)Q_i(z,p)+\alpha\Big[\pi_i+\delta\max_{p'}Q_i(z',p')\Big],
\end{equation}
and leaves all other entries unchanged. It charges a uniformly random price with probability $e^{-\lambda t}$ and the price with the highest estimated value otherwise. We set $\alpha=0.15$, as in the main experiment of \citet{calvano2020}, and compare the results with those for a lower learning rate in Section~\ref{sec:alpha}. Prices are chosen from 15 equally spaced points on $[1.30,2.00]$, an interval that contains the long-run average of all three benchmarks at every $s$. The grid is the same for all values of $s$, so that differences across $s$ do not reflect differences in the grid.

In the baseline the observed state consists of the current customer base and both firms' prices in the last period, $z_t=(b_t,p_{1,t-1},p_{2,t-1})$. The algorithm can thus condition both on what is payoff-relevant and on the history that reward-and-punishment schemes require. Appendix~\ref{app:design} varies what the algorithms observe.

\subsection{Length of training}

With 15 points for the base and $15^2$ price histories, the state space is 15 times as large as in \citet{calvano2020}. We choose $\lambda$ to hold fixed the expected number of exploratory visits per entry of the Q-matrix, $\nu=1/(\lambda\times\text{states}\times\text{prices})$. The representative experiment in \citet{calvano2020} has $\nu=74$. With switching costs this turns out to be too short. The state moves stochastically, and at $\nu=74$ many sessions end with strategies that are far from best responses to one another. We therefore use $\nu=1{,}185$, or 16 times as much exploration, as the baseline, and report results for training lengths from $\nu=74$ to $\nu=4{,}741$. Each baseline session lasts 600 million periods. As in the rest of the literature, these long horizons are best interpreted as offline training in a simulated market before deployment.

\subsection{Deep Q-learning}\label{sec:deep}

Tabular Q-learning is transparent and dominates the literature, but it learns each state separately and is therefore slow. Firms are more likely to use methods that generalize across states. We therefore also study the deep Q-network of \citet{mnih2015}, which replaces the table by a neural network. The network receives the firm's share of the customer base and both firms' last prices as continuous inputs, passes them through two hidden layers of 32 units each, and returns the estimated value of each of the 15 prices. After every period it is updated on a random sample of 64 observations from the last 20{,}000 periods, with targets computed from a copy of the network that is refreshed every 1{,}000 periods. Training lasts 1.5 million periods, or 0.25\% of the length of a baseline session. Appendix~\ref{app:numerics} gives the details and explains how we chose the learning rate and the size of the network. After training we evaluate the network at every point of the state space, so all outcome measures below are computed in the same way as for Q-learning.

\subsection{Outcomes}

For each parameter combination we run many independent sessions, freeze the learned strategies, and measure long-run averages. The main outcome is the \emph{overcharge}, $\bar p/p^M-1$. For comparability with the literature we also report the profit gain,
\begin{equation}
\Delta^M=\frac{\bar\pi-\pi^M}{\pi^J-\pi^M},\qquad \Delta^S=\frac{\bar\pi-\pi^S}{\pi^J-\pi^S},
\end{equation}
which is 0 at the respective benchmark and 1 at the joint profit maximum. $\Delta^S$ is the index used in the literature, and the two coincide when $s=0$.

Prices above $p^M$ need not reflect coordination. An algorithm might simply fail to learn the value of investing in customers, in which case it would overcharge no matter whom it faced. To separate the two, we also train a \emph{single} algorithm against a rival that plays the MPE strategy. The best response to the MPE strategy is the MPE strategy, so a competent learner should end up at $p^M$. Because the rival's strategy is fixed, less training is needed, and we use $\nu=74$, or $\nu=296$ with the lower learning rate. This gives the decomposition
\begin{equation}\label{eq:decomp}
\underbrace{\bar p-p^M}_{\text{overcharge}}=\underbrace{(\bar p_{\text{solo}}-p^M)}_{\text{learning failure}}+\underbrace{(\bar p-\bar p_{\text{solo}})}_{\text{interaction}} .
\end{equation}
Finally, for each pair of learned strategies we compute each firm's exact gain from switching to a best response against its rival's frozen strategy, and the response of the rival to a one-period undercut of 0.15, the same experiment as in Proposition~\ref{prop:response}.

\section{Results}\label{sec:results}

\subsection{Prices and the choice of benchmark}

\begin{figure}[t]
\centering
\includegraphics[width=\textwidth]{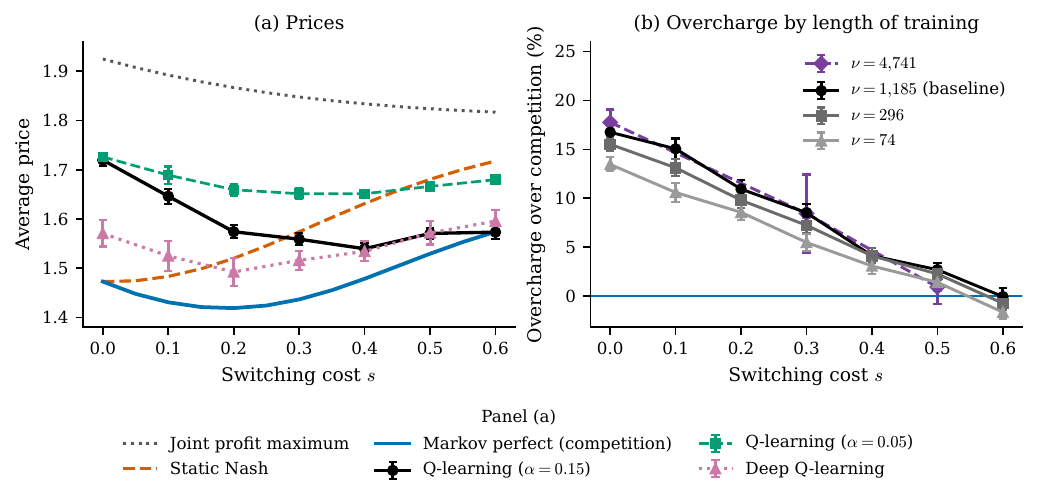}
\caption{Algorithmic prices and switching costs. Panel (a): average price charged by Q-learning algorithms with the baseline learning rate ($\alpha=0.15$) and a lower one ($\alpha=0.05$), and by deep Q-learning algorithms (Section~\ref{sec:alpha}), and the three benchmarks. Panel (b) refers to the baseline learning rate. It shows the overcharge relative to the Markov perfect equilibrium, by length of training, where $\nu$ is the expected number of exploratory visits per entry of the Q-matrix. Bars show 95\% confidence intervals.}
\label{fig:main}
\end{figure}

Table~\ref{tab:main} and Figure~\ref{fig:main}(a) present the main results. Without switching costs the algorithms charge 1.720 on average, against a competitive price of 1.473. The profit gain is 0.74. It rises to 0.79 when the algorithms observe only past prices (Appendix~\ref{app:design}), as in \citet{calvano2020}, who report gains of about 0.85. The baseline algorithms also track the customer base, which is irrelevant for payoffs at $s=0$ but still has to be learned about.

\begin{table}[tbp]
\centering
\caption{Algorithmic prices and the choice of benchmark}\label{tab:main}
\small
\setlength{\tabcolsep}{4pt}
\begin{tabular}{@{}ccccccccccc@{}}
\toprule
 & & \multicolumn{3}{c}{Benchmark prices} & \multicolumn{4}{c}{Algorithms} & \multicolumn{2}{c}{Sessions (\%)}\\
\cmidrule(lr){3-5}\cmidrule(lr){6-9}\cmidrule(l){10-11}
$s$ & Switch & MPE & Static & Joint & Price & Over- & Gain & Gain & Above & of which\\
 & (\%) & $p^M$ & $p^S$ & $p^J$ & $\bar p$ & charge (\%) & $\Delta^S$ & $\Delta^M$ & $p^M$ & $\le p^S$\\
\midrule
0.0 & 47 & 1.473 & 1.473 & 1.925 & 1.720 & 16.7 & 0.74 & 0.74 & 100 & 0 \\
 & & & & & (0.006) & (0.4) & (0.01) & (0.01) & & \\
0.1 & 38 & 1.431 & 1.483 & 1.892 & 1.646 & 15.1 & 0.57 & 0.65 & 100 & 0 \\
 & & & & & (0.008) & (0.5) & (0.02) & (0.02) & & \\
0.2 & 29 & 1.419 & 1.520 & 1.867 & 1.574 & 10.9 & 0.24 & 0.51 & 100 & 13 \\
 & & & & & (0.007) & (0.5) & (0.03) & (0.02) & & \\
0.3 & 22 & 1.437 & 1.574 & 1.848 & 1.559 & 8.5 & $-$0.16 & 0.43 & 100 & 63 \\
 & & & & & (0.006) & (0.4) & (0.04) & (0.02) & & \\
0.4 & 15 & 1.479 & 1.631 & 1.834 & 1.540 & 4.1 & $-$1.13 & 0.24 & 90 & 98 \\
 & & & & & (0.006) & (0.4) & (0.08) & (0.03) & & \\
0.5 & 11 & 1.529 & 1.681 & 1.824 & 1.571 & 2.7 & $-$2.23 & 0.18 & 82 & 98 \\
 & & & & & (0.006) & (0.4) & (0.13) & (0.03) & & \\
0.6 & 8 & 1.574 & 1.718 & 1.817 & 1.573 & $-$0.1 & $-$5.47 & $-$0.12 & 53 & 97 \\
 & & & & & (0.007) & (0.4) & (0.29) & (0.05) & & \\
\bottomrule
\end{tabular}
\begin{minipage}{0.97\textwidth}\footnotesize\smallskip
\emph{Notes:} Averages over 60 sessions for each value of $s$; standard errors in parentheses. ``Switch'' is the share of customers who buy from the other firm in a period in the MPE. The overcharge is $\bar p/p^M-1$. $\Delta^S$ and $\Delta^M$ are profit gains relative to the static and the Markov perfect benchmark (0 = benchmark, 1 = joint profit maximum). The last column gives the share of the sessions with $\bar p>p^M$ in which $\bar p\le p^S$.
\end{minipage}
\end{table}

Two facts stand out. First, algorithms overcharge, but less so when switching costs are higher. The overcharge falls from 16.7\% at $s=0$ to 10.9\% at $s=0.2$, 4.1\% at $s=0.4$ and $-$0.1\% at $s=0.6$, where it is no longer distinguishable from zero. The algorithmic price itself falls from 1.720 to about 1.540 at $s=0.4$ and then rises slightly with the competitive price.

Second, the conventional benchmark gives a very different picture. The index used in the literature, $\Delta^S$, falls from 0.74 to 0.24 at $s=0.2$ and is negative from $s=0.3$ on. At $s=0.3$ the average algorithmic price of 1.559 is slightly below the static Nash price of 1.574, although it is 8.5\% above the competitive price. Every session at that switching cost has an overcharge, and 63\% of them would pass a test based on the static benchmark. From $s=0.4$ on, nearly all sessions with an overcharge would do so. The static benchmark is thus biased in the direction that hides overcharges, as Corollary~\ref{cor:gap} predicts, and it hides the largest share of overcharges when switching costs are high. More competition does not solve the problem. With three firms the static Nash price exceeds the competitive price by 17\% when about 10\% of customers switch per period, compared with 10\% in the duopoly at the same rate of switching (Appendix~\ref{app:three}).

\subsection{Where the overcharge comes from}

\begin{table}[tbp]
\centering
\caption{Sources of the overcharge and properties of the learned strategies}\label{tab:sources}
\small
\setlength{\tabcolsep}{5pt}
\begin{tabular}{@{}cccccccccc@{}}
\toprule
 & \multicolumn{3}{c}{Overcharge (\% of $p^M$)} & \multicolumn{4}{c}{Gain from best response} & \multicolumn{2}{c}{Response to undercut}\\
\cmidrule(lr){2-4}\cmidrule(lr){5-8}\cmidrule(l){9-10}
$s$ & Two al- & One al- & Differ- & Solo & \multicolumn{3}{c}{Two algorithms} & Algo- & MPE\\
\cmidrule(lr){6-8}
 & gorithms & gorithm & ence & (\%) & Mean (\%) & Median (\%) & $<$1\% & rithms & \\
\midrule
0.0 & 16.7 & $-$1.6 & 18.3 & 0.00 & 1.6 & 1.4 & 47 & $-$0.193 & 0.000 \\
 & (0.4) & (0.0) & (0.4) & (0.00) & (0.3) & & & (0.014) & \\
0.1 & 15.1 & 0.5 & 14.5 & 0.01 & 2.9 & 1.2 & 47 & $-$0.202 & $-$0.010 \\
 & (0.5) & (0.0) & (0.5) & (0.00) & (0.5) & & & (0.012) & \\
0.2 & 10.9 & $-$0.4 & 11.4 & 0.04 & 7.1 & 8.0 & 17 & $-$0.159 & $-$0.023 \\
 & (0.5) & (0.1) & (0.5) & (0.01) & (0.9) & & & (0.010) & \\
0.3 & 8.5 & $-$0.4 & 8.9 & 0.17 & 9.6 & 10.9 & 10 & $-$0.160 & $-$0.038 \\
 & (0.4) & (0.1) & (0.4) & (0.01) & (1.0) & & & (0.008) & \\
0.4 & 4.1 & $-$0.6 & 4.7 & 0.18 & 14.2 & 17.0 & 7 & $-$0.136 & $-$0.053 \\
 & (0.4) & (0.0) & (0.4) & (0.01) & (1.6) & & & (0.007) & \\
0.5 & 2.7 & $-$0.9 & 3.6 & 0.35 & 11.9 & 16.1 & 3 & $-$0.146 & $-$0.061 \\
 & (0.4) & (0.0) & (0.4) & (0.01) & (1.1) & & & (0.008) & \\
0.6 & $-$0.1 & $-$0.8 & 0.7 & 0.48 & 12.3 & 13.7 & 2 & $-$0.146 & $-$0.061 \\
 & (0.4) & (0.1) & (0.4) & (0.04) & (1.1) & & & (0.008) & \\
\bottomrule
\end{tabular}
\begin{minipage}{0.97\textwidth}\footnotesize\smallskip
\emph{Notes:} Averages over 60 sessions; standard errors in parentheses. ``One algorithm'' is a single algorithm trained against a rival that plays the MPE strategy. The gain from a best response is the increase in discounted profit from replacing the learned strategy by the exact best response to the rival's strategy, on the states visited in the long run. The mean is taken over both firms; the median refers to the larger of the two gains in each session, and ``$<$1\%'' gives the percentage of sessions in which that larger gain is below 1\%. The last two columns show the change in the rival's price one period after a one-period undercut of 0.15.
\end{minipage}
\end{table}

An overcharge could simply mean that the algorithms do not grasp the dynamics of the market. In particular, an algorithm that fails to see the future value of customers would behave like a static firm and overcharge for that reason alone. Table~\ref{tab:sources} shows that this is not the case. A single algorithm that faces a competitive rival ends up within 1.6\% of the competitive price at every switching cost, and slightly below it in all cases but one. Its remaining gain from a full best response never exceeds 0.5\% of profit. The algorithm thus learns to invest in its customer base almost perfectly, although nothing in its design refers to customers, bases or future demand beyond the state variable. These deviations are within half a step of the price grid.

It follows from \eqref{eq:decomp} that the whole overcharge comes from the interaction between two learning algorithms. The same algorithm that prices competitively against a competitive rival overcharges by 16.7\% when it learns alongside a copy of itself.

\subsection{Why switching costs reduce the overcharge}\label{sec:why}

The theory of repeated games suggests why the interaction becomes weaker. Consider the simplest collusive scheme, in which both firms charge the joint profit-maximizing price and revert to the MPE forever after any deviation. Table~\ref{tab:collusion} reports the incentives in this scheme, computed exactly for the model of Section~\ref{sec:model}.

We begin with a deviation at equal customer bases. Switching costs work through two channels. They reduce the immediate gain from undercutting, because fewer customers respond, from 22\% of a period's collusive profit at $s=0$ to 3\% at $s=0.5$. But they reduce the punishment by more. Competition is softer when switching costs are high, so profits in the punishment phase rise from 66\% to 81\% of collusive profits, and the deviator keeps part of the customer base it has won. The future loss that deters a deviation falls from 6.4 to 3.5 periods' worth of collusive profit. On net, the loss from deviating shrinks from 31\% to 17\% of the value of colluding.

There is a further effect that is specific to markets with a customer base. The base moves stochastically even while firms collude, so collusion must also be sustained when one firm has fewer customers than the other. That firm earns less from the collusive price and has more to gain from undercutting. Collusion is an equilibrium only if the firms are patient enough to resist the temptation at every base that can arise. The discount factor that this requires rises steeply, from 0.39 at $s=0$ to 0.51 at $s=0.3$, 0.88 at $s=0.5$ and 0.96 at $s=0.6$. Very unequal bases are rare, but the increase is large even if we consider only bases that occur in at least 1\% of periods. The critical discount factor then reaches 0.71 at $s=0.5$ and 0.84 at $s=0.6$. Its level depends on how much the customer base fluctuates. When we raise $K$ from 15 to 35, which reduces the standard deviation of the base at $s=0.5$ from 6.5 to 2.7 percentage points, the critical discount factor for these common bases is 0.42 at $s=0.3$, 0.54 at $s=0.5$ and 0.58 at $s=0.6$. For all bases it is then 0.86 instead of 0.96 at $s=0.6$. Volatile market shares and switching costs thus reinforce each other in making collusion harder to sustain. The effect sets in at intermediate switching costs. Up to $s=0.2$ the net loss from deviating at $\delta=0.95$ barely changes. \citet{padilla1995} also finds that switching costs make collusion harder to sustain, in an overlapping-generations model with homogeneous goods, because punishments become less severe.

\begin{table}[tbp]
\centering
\caption{Switching costs and the sustainability of collusion}\label{tab:collusion}
\small
\setlength{\tabcolsep}{5pt}
\begin{tabular}{@{}cccccccccc@{}}
\toprule
 & \multicolumn{3}{c}{Critical discount factor} & & \multicolumn{5}{c}{Incentives at $\delta=0.95$}\\
\cmidrule(lr){2-4}\cmidrule(l){6-10}
$s$ & Equal & Common & All & & Current & Future loss & Punishment & \multicolumn{2}{c}{Net loss (\%)}\\
\cmidrule(l){9-10}
 & bases & bases & bases & & gain (\%) & (periods) & profit (\%) & Equal & Worst\\
\midrule
0.0 & 0.39 & 0.39 & 0.39 & & 22.0 & 6.4 & 66 & 31 & 31 \\
0.1 & 0.39 & 0.41 & 0.41 & & 19.7 & 7.0 & 63 & 34 & 34 \\
0.2 & 0.39 & 0.42 & 0.45 & & 15.7 & 6.9 & 64 & 33 & 33 \\
0.3 & 0.40 & 0.45 & 0.51 & & 11.1 & 6.1 & 68 & 30 & 29 \\
0.4 & 0.41 & 0.59 & 0.68 & & 6.8 & 4.8 & 74 & 24 & 21 \\
0.5 & 0.43 & 0.71 & 0.88 & & 3.4 & 3.5 & 81 & 17 & 10 \\
0.6 & 0.44 & 0.84 & 0.96 & & 1.0 & 2.5 & 87 & 12 & $-$3 \\
\bottomrule
\end{tabular}
\begin{minipage}{0.97\textwidth}\footnotesize\smallskip
\emph{Notes:} Collusion at the joint profit-maximizing price with permanent reversion to the MPE after an optimal deviation. ``Equal bases'' refers to a deviation when each firm has half of the customers, ``common bases'' requires that no firm gains from deviating at any base that occurs in at least 1\% of periods while firms collude, and ``all bases'' extends this requirement to every base that can be reached. The current gain and the future loss are measured in units of one period's collusive profit. Punishment profit is discounted profit in the MPE relative to collusion. The net loss from deviating is measured relative to the value of colluding, at equal bases and at the base where it is smallest. A negative value means that a firm gains from deviating.
\end{minipage}
\end{table}

The algorithms have to find collusive strategies by trial and error, and smaller incentives are harder to learn. The moving customer base adds a second difficulty, because it makes the consequences of a deviation harder to detect. The learned strategies bear this out. Without switching costs, the average firm could raise its discounted profit by only 1.6\% by switching to a best response, and in 47\% of sessions neither firm could gain as much as 1\%. At $s=0.3$ and $s=0.5$ the average gain is 9.6\% and 11.9\%, and few sessions come close to a mutual best response. Section~\ref{sec:alpha} shows that these gains disappear when the algorithms learn more slowly, and that the overcharge still falls with the switching cost.

\subsection{Responses to a price cut}\label{sec:response}

\begin{figure}[t]
\centering
\includegraphics[width=\textwidth]{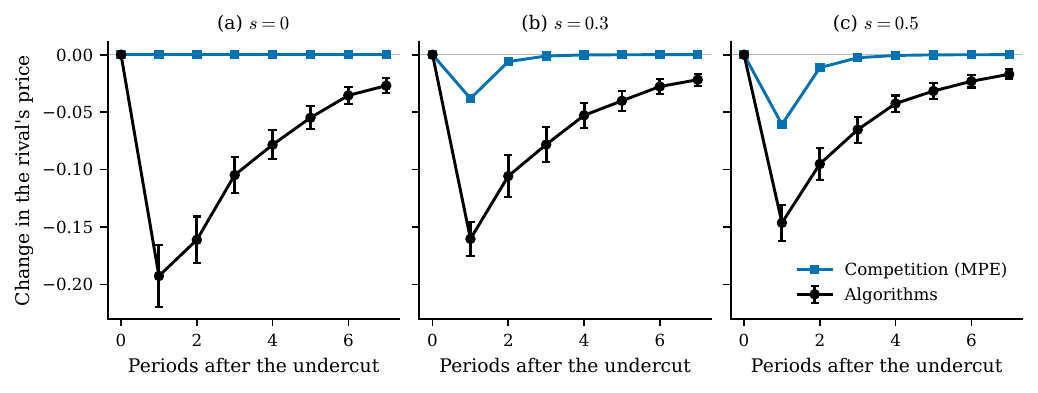}
\caption{Response of the rival's price to a one-period undercut of 0.15 in period 0. Algorithms: average over 60 sessions with 95\% confidence intervals. Competition: expected response in the Markov perfect equilibrium.}
\label{fig:ir}
\end{figure}

How do the algorithms react when a rival undercuts them? Figure~\ref{fig:ir} shows the answer. The algorithms cut their prices sharply and return only gradually. As Proposition~\ref{prop:response} leads one to expect, the competitive response has the same sign and a similar shape once customers face switching costs, and it grows with $s$. The difference is one of size. In the period after the undercut, the algorithms' response is 4.2 times the competitive response at $s=0.3$ and 2.4 times at $s=0.5$. The presence of a response is therefore not evidence of collusion, but a response well in excess of the competitive one calls for an explanation.

With access to the algorithms the two sources of the response can be separated. An undercut changes two things that the rival observes, the customer base and last period's prices. We change them one at a time and record the price that the rival's learned strategy prescribes in the next period. If only the base changes, the rival lowers its price by 0.07 at both $s=0.3$ and $s=0.5$. Once the base has changed, the observed price cut lowers the rival's price by a further 0.09 and 0.08, which is about half of the full response. If instead only the observed prices change and the base stays the same, the rival lowers its price by 0.12 and 0.11. Observed prices would have no effect, in either order, if the rival's strategy depended on the customer base alone, as it does under competition. The two parts thus separate what Markov perfect competition can explain from what it cannot. The usual diagnostic mixes them, but a test that changes past prices while holding the customer base fixed does not.

\subsection{Other learning algorithms}\label{sec:alpha}

How much do these results depend on the learning algorithm? We look at two alternatives. The first is Q-learning with a lower learning rate, the second is deep Q-learning.

\begin{table}[p]
\centering
\caption{Other learning algorithms}\label{tab:alpha05}
\small
\setlength{\tabcolsep}{4.5pt}
\begin{tabular}{@{}ccccccccccc@{}}
\toprule
 & & \multicolumn{2}{c}{Overcharge (\%)} & \multicolumn{2}{c}{Profit gain} & Sessions & \multicolumn{2}{c}{Best response} & \multicolumn{2}{c}{Resp.\ to undercut}\\
\cmidrule(lr){3-4}\cmidrule(lr){5-6}\cmidrule(lr){8-9}\cmidrule(l){10-11}
$s$ & Price & Two al- & One al- & $\Delta^S$ & $\Delta^M$ & $\le p^S$ & Gain & $<$1\% & Algo- & MPE\\
 & & gorithms & gorithm & & & (\%) & (\%) & (\%) & rithms & \\
\midrule
\multicolumn{11}{@{}l}{\emph{Panel A: Q-learning with a lower learning rate ($\alpha=0.05$)}}\\
0.0 & 1.726 & 17.2 & $-$1.6 & 0.77 & 0.77 & 0 & 0.8 & 60 & $-$0.149 & 0.000 \\
 & (0.004) & (0.3) & (0.0) & (0.01) & (0.01) & & (0.2) & & (0.011) & \\
0.1 & 1.689 & 18.1 & 0.6 & 0.70 & 0.75 & 0 & 0.7 & 75 & $-$0.213 & $-$0.010 \\
 & (0.009) & (0.6) & (0.0) & (0.02) & (0.02) & & (0.3) & & (0.012) & \\
0.2 & 1.659 & 16.9 & $-$0.6 & 0.59 & 0.73 & 0 & 0.5 & 72 & $-$0.209 & $-$0.023 \\
 & (0.006) & (0.4) & (0.0) & (0.02) & (0.01) & & (0.2) & & (0.012) & \\
0.3 & 1.651 & 14.9 & 0.3 & 0.42 & 0.72 & 5 & 0.3 & 82 & $-$0.230 & $-$0.038 \\
 & (0.005) & (0.4) & (0.0) & (0.03) & (0.01) & & (0.1) & & (0.010) & \\
0.4 & 1.651 & 11.7 & $-$0.4 & 0.13 & 0.69 & 18 & 0.3 & 80 & $-$0.202 & $-$0.053 \\
 & (0.003) & (0.2) & (0.0) & (0.03) & (0.01) & & (0.1) & & (0.008) & \\
0.5 & 1.666 & 8.9 & $-$0.6 & $-$0.35 & 0.66 & 78 & 0.3 & 85 & $-$0.185 & $-$0.061 \\
 & (0.003) & (0.2) & (0.1) & (0.04) & (0.01) & & (0.1) & & (0.010) & \\
0.6 & 1.680 & 6.7 & $-$0.6 & $-$1.34 & 0.59 & 100 & 0.8 & 62 & $-$0.195 & $-$0.061 \\
 & (0.003) & (0.2) & (0.0) & (0.10) & (0.02) & & (0.2) & & (0.009) & \\
\addlinespace
\multicolumn{11}{@{}l}{\emph{Panel B: deep Q-learning}}\\
0.0 & 1.571 & 6.6 & $-$1.6 & 0.32 & 0.32 & 0 & 0.5 & 90 & $-$0.098 & 0.000 \\
 & (0.014) & (0.9) & (0.0) & (0.04) & (0.04) & & (0.4) & & (0.018) & \\
0.1 & 1.525 & 6.6 &  & 0.12 & 0.29 & 42 & 3.4 & 65 & $-$0.069 & $-$0.010 \\
 & (0.016) & (1.1) &  & (0.06) & (0.05) & & (1.5) & & (0.012) & \\
0.2 & 1.492 & 5.2 &  & $-$0.21 & 0.22 & 72 & 6.3 & 45 & $-$0.080 & $-$0.023 \\
 & (0.014) & (1.0) &  & (0.07) & (0.05) & & (2.7) & & (0.019) & \\
0.3 & 1.516 & 5.5 & 0.3 & $-$0.47 & 0.29 & 89 & 1.0 & 75 & $-$0.110 & $-$0.038 \\
 & (0.010) & (0.7) & (0.0) & (0.08) & (0.04) & & (0.6) & & (0.014) & \\
0.4 & 1.534 & 3.8 &  & $-$1.18 & 0.22 & 100 & 5.7 & 55 & $-$0.082 & $-$0.053 \\
 & (0.010) & (0.7) &  & (0.14) & (0.05) & & (2.9) & & (0.011) & \\
0.5 & 1.572 & 2.8 & 0.3 & $-$2.15 & 0.20 & 100 & 1.6 & 55 & $-$0.099 & $-$0.061 \\
 & (0.012) & (0.8) & (0.0) & (0.29) & (0.07) & & (0.6) & & (0.012) & \\
0.6 & 1.596 & 1.4 &  & $-$4.30 & 0.08 & 100 & 5.8 & 35 & $-$0.080 & $-$0.061 \\
 & (0.011) & (0.7) &  & (0.60) & (0.10) & & (2.2) & & (0.010) & \\
\bottomrule
\end{tabular}
\begin{minipage}{0.97\textwidth}\footnotesize\smallskip
\emph{Notes:} Averages over 40 sessions in Panel A and 20 sessions in Panel B for each value of $s$; standard errors in parentheses. Definitions are as in Tables~\ref{tab:main} and~\ref{tab:sources}. ``Sessions $\le p^S$'' is the share of the sessions with an overcharge in which the price does not exceed the static Nash price. Single deep Q-networks were trained for three values of $s$ (10 sessions each).
\end{minipage}
\end{table}

\emph{Slower learning.} The learning rate $\alpha$ governs how much weight an algorithm puts on its latest experience. With $\alpha=0.15$ an entry of the Q-matrix reflects mainly the last ten or so visits. This matters little when outcomes are deterministic, as they are once the rival's price has settled in the environment of \citet{calvano2020}. Here the customer base moves stochastically, so the estimates never stop fluctuating, however long the training lasts. Longer training does not remove the large gains from a best response in Table~\ref{tab:sources} (at $s=0.5$ the average gain is still 16.2\% with four times the baseline training), but a lower learning rate should.

Panel A of Table~\ref{tab:alpha05} confirms this for $\alpha=0.05$. The average gain from a best response is now below 1\% at every switching cost, and in most sessions neither firm could gain as much as 1\%. The algorithms thus reach strategies that are close to mutual best responses, and yet they overcharge. A single algorithm that faces a competitive rival again learns to price within 1.6\% of the competitive level. In this environment the MPE is the only equilibrium we find in strategies that depend on the customer base alone, so the high prices point to strategies that condition on past prices. The learned strategies confirm this. At $s=0.5$ the rival lowers its price by 0.14 when only the observed prices change.

Does this reaction deter price cuts? To answer this question we compute how much a firm could gain if, in every period, it could charge either the price that its learned strategy prescribes or any lower price. We do so for two versions of the rival, both of which follow the rival's learned strategy. The first observes the firm's actual prices. The second observes the actual customer base, but instead of the firm's actual price it observes the price that the firm's strategy prescribes given the history that this rival has seen. It can therefore react to the customers it loses, but not to the price cut itself. When price cuts are observed, the firm could gain only 0.5\% of discounted profit at $s=0$, 0.1\% at $s=0.3$ and 0.2\% at $s=0.5$. When they are not observed, it could gain 2.8\%, 1.9\% and 1.0\%. The rival's attention to past prices thus deters price cuts, which is what the term collusion refers to in this literature. The differences are 2.3, 1.7 and 0.8 percentage points, with standard errors of at most 0.2. This deterrent is much weaker when switching costs are high, in line with the theory in Section~\ref{sec:why}. The results are almost the same if the firm may also raise its price.

With the baseline learning rate of $\alpha=0.15$ the differences are 2.0, 3.9 and 0.2 percentage points, with standard errors of at most 0.4. At $s=0.5$, where the overcharge is small, observed prices do not deter price cuts. If the firm may also raise its price, it even gains more from deviating when its prices are observed, 11.9\% compared with 4.3\%, because it can use them to influence the rival's later prices. Fast learners thus fail to develop effective punishments in markets with high switching costs. \Citet{moraes2026} find that optimal deviations from Q-learning strategies are profitable in a market without switching costs, and conclude that the high prices are not sustained by deterrence. In our setting, whether observed prices deter price cuts depends on the learning rate and on the switching cost.

The static benchmark misses many of the cases in which slow learners sustain high prices. At $s=0.5$ three things coincide in 26 of the 40 sessions. The price exceeds the competitive price, by 8.5\% on average, neither firm could gain as much as 1\% from a different strategy, and the price nevertheless passes the static test. The conclusion is almost the same if we follow the common practice of comparing a firm's markup with the static margin $D/|\partial D/\partial p|$ evaluated at the prices that the firms actually charge. In 25 of the 26 sessions the average markup does not exceed this margin.

The overcharge again declines with the switching cost, from 17.2\% at $s=0$ to 14.9\% at $s=0.3$, 8.9\% at $s=0.5$ and 6.7\% at $s=0.6$, but it does so more slowly than in the baseline and does not vanish. It hardly changes up to $s=0.2$ and declines from there on, which is also where the net loss from deviating in Table~\ref{tab:collusion} begins to shrink. Part of the decline reflects the fact that there is less to gain. Competitive prices rise with the switching cost beyond $s=0.2$ while the joint profit-maximizing price falls. As a share of the distance between the two prices, the overcharge goes from 56\% at $s=0$ to 44\% at $s=0.6$, and the profit gain $\Delta^M$ from 0.77 to 0.59. The comparison between learning rates suggests that the rest of the decline in the baseline comes from noise that keeps fast learners from coordinating in markets with high switching costs.

\emph{Deep Q-learning.} Panel B reports the results for the neural network. A single network that faces a competitive rival prices within 1.6\% of the competitive level, which is less than the step of the price grid, after a small fraction of the training that Q-learning needs. Two networks that learn together overcharge, but less than two Q-learning algorithms do. The learned strategies are not as consistently close to mutual best responses as in Panel A. The average gain from a best response is at most 6.3\%, and in 35\% to 90\% of sessions neither firm could gain as much as 1\%. Without switching costs the overcharge is 6.6\% and the profit gain is 0.32. This is in line with recent evidence on deep learning in markets without switching costs. \citet{deng2026} find that deep Q-networks price closer to the Nash equilibrium than tabular Q-learning, and \citet{frick2026} reports an average profit gain of about 0.3 for an actor-critic method.

The pattern across switching costs is the same as before. The overcharge falls from 6.6\% at $s=0$ to 5.5\% at $s=0.3$, 2.8\% at $s=0.5$ and 1.4\% at $s=0.6$. The static benchmark hides it even more thoroughly than in the case of Q-learning, because the networks stay closer to the competitive price. The index $\Delta^S$ is negative from $s=0.2$ on, and at $s\ge 0.3$ at least 89\% of the sessions with an overcharge would pass the static test. The rival's response to an undercut exceeds the competitive response by a factor of 2.9 at $s=0.3$ and 1.6 at $s=0.5$.

The three algorithms thus disagree on how high prices are, but they agree on the main findings. Algorithms that price competitively on their own overcharge when they learn together, the overcharge shrinks as switching costs rise, and the static benchmark hides most of it when they are high.

\section{AI agents on the consumers' side}\label{sec:agents}

So far AI has set prices. We now let AI act for consumers as well. Suppose that a share $\theta$ of customers use AI agents that search, compare and switch on their behalf, so that these customers face no switching cost. The remaining customers face $s=0.5$, the value at which about 11\% of customers switch per period, as in the case of retail deposits. Demand is a weighted average of the two groups, and only customers without agents are attached to a firm. Firms cannot price discriminate between the groups. The question is what happens as $\theta$ rises from 0 to 1.

\begin{figure}[t]
\centering
\includegraphics[width=\textwidth]{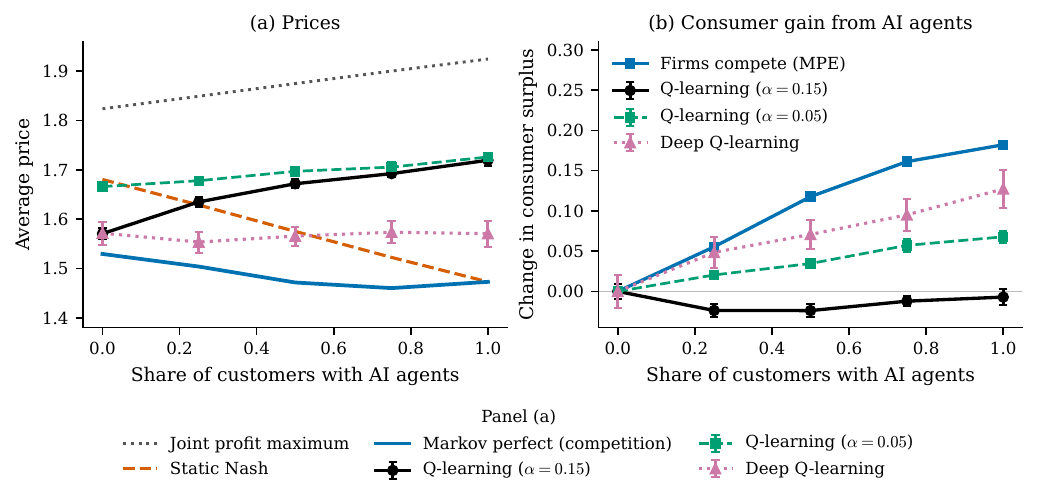}
\caption{Effects of consumers' AI agents. Panel (a): prices as a function of the share of customers whose agent eliminates the switching cost of $s=0.5$. Panel (b): change in consumer surplus relative to a market without agents.  Bars show 95\% confidence intervals.}
\label{fig:agents}
\end{figure}

Table~\ref{tab:agents} and Figure~\ref{fig:agents} show the results. When firms compete, the spread of AI agents is good for consumers in every respect. The competitive price falls from 1.529 to 1.473, passing through a minimum when three quarters of customers have agents. Consumer surplus per period rises by 0.182. Consumers with agents no longer bear switching costs, and all consumers benefit from lower prices.

\begin{table}[tbp]
\centering
\caption{AI agents that eliminate switching costs}\label{tab:agents}
\small
\setlength{\tabcolsep}{5pt}
\begin{tabular}{@{}cccccccccc@{}}
\toprule
Share & \multicolumn{2}{c}{Benchmarks} & \multicolumn{3}{c}{Algorithms} & \multicolumn{2}{c}{Consumer surplus} & \multicolumn{2}{c}{Change from $\theta=0$}\\
\cmidrule(lr){2-3}\cmidrule(lr){4-6}\cmidrule(lr){7-8}\cmidrule(l){9-10}
with & MPE & Static & Price & Over- & $\le p^S$ & MPE & Algo- & MPE & Algo-\\
agents $\theta$ & & & & charge (\%) & (\%) & & rithms & & rithms\\
\midrule
\multicolumn{10}{@{}l}{\emph{Panel A: baseline ($\alpha=0.15$)}}\\
0.00 & 1.529 & 1.681 & 1.571 & 2.7 & 98 & 0.533 & 0.500 & 0.000 & 0.000 \\
 & & & (0.006) & (0.4) & & & (0.005) & & (0.000) \\
0.25 & 1.504 & 1.629 & 1.635 & 8.7 & 38 & 0.588 & 0.476 & 0.055 & $-$0.024 \\
 & & & (0.005) & (0.3) & & & (0.004) & & (0.007) \\
0.50 & 1.472 & 1.575 & 1.672 & 13.6 & 0 & 0.651 & 0.476 & 0.118 & $-$0.024 \\
 & & & (0.005) & (0.3) & & & (0.004) & & (0.006) \\
0.75 & 1.460 & 1.523 & 1.692 & 15.9 & 0 & 0.694 & 0.487 & 0.161 & $-$0.012 \\
 & & & (0.004) & (0.3) & & & (0.003) & & (0.006) \\
1.00 & 1.473 & 1.473 & 1.720 & 16.7 & 0 & 0.715 & 0.492 & 0.182 & $-$0.007 \\
 & & & (0.006) & (0.4) & & & (0.005) & & (0.007) \\
\addlinespace
\multicolumn{10}{@{}l}{\emph{Panel B: slower learning ($\alpha=0.05$)}}\\
0.00 & & & 1.666 & 8.9 & 78 & & 0.418 & & 0.000 \\
 & & & (0.003) & (0.2) & & & (0.002) & & (0.000) \\
0.25 & & & 1.678 & 11.6 & 0 & & 0.439 & & 0.020 \\
 & & & (0.003) & (0.2) & & & (0.002) & & (0.003) \\
0.50 & & & 1.697 & 15.3 & 0 & & 0.453 & & 0.035 \\
 & & & (0.003) & (0.2) & & & (0.002) & & (0.003) \\
0.75 & & & 1.706 & 16.8 & 0 & & 0.475 & & 0.057 \\
 & & & (0.005) & (0.3) & & & (0.004) & & (0.005) \\
1.00 & & & 1.726 & 17.2 & 0 & & 0.486 & & 0.068 \\
 & & & (0.004) & (0.3) & & & (0.004) & & (0.004) \\
\addlinespace
\multicolumn{10}{@{}l}{\emph{Panel C: deep Q-learning}}\\
0.00 & & & 1.572 & 2.8 & 100 & & 0.498 & & 0.000 \\
 & & & (0.012) & (0.8) & & & (0.011) & & (0.000) \\
0.25 & & & 1.554 & 3.3 & 94 & & 0.547 & & 0.048 \\
 & & & (0.011) & (0.7) & & & (0.010) & & (0.015) \\
0.50 & & & 1.566 & 6.4 & 55 & & 0.569 & & 0.071 \\
 & & & (0.010) & (0.7) & & & (0.009) & & (0.014) \\
0.75 & & & 1.574 & 7.8 & 11 & & 0.593 & & 0.095 \\
 & & & (0.012) & (0.8) & & & (0.010) & & (0.015) \\
1.00 & & & 1.571 & 6.6 & 0 & & 0.626 & & 0.127 \\
 & & & (0.014) & (0.9) & & & (0.012) & & (0.016) \\
\bottomrule
\end{tabular}
\begin{minipage}{0.97\textwidth}\footnotesize\smallskip
\emph{Notes:} A share $\theta$ of customers have no switching cost; the others have $s=0.5$. The case $\theta=1$ is the market with $s=0$ in Section~\ref{sec:results}. In Panel A, 60 sessions for $\theta=0$ and $\theta=1$ and 40 otherwise; in Panel B, 40 and 30; in Panel C, 20. Standard errors in parentheses. The benchmarks are the same in all panels. ``$\le p^S$'' is the share of the sessions with an overcharge in which the price does not exceed the static Nash price. Consumer surplus is per customer and period, net of switching costs.
\end{minipage}
\end{table}

When algorithms set prices, the outcome is very different. In the baseline the price rises with the share of agents, from 1.571 to 1.720, an increase of 9.5\%. With slower learning it rises from 1.666 to 1.726, or by 3.6\%. With deep Q-learning it hardly changes. It is 1.572 without agents and 1.571 when all customers have them. In all three cases the overcharge grows, because customers who become mobile make high prices easier to sustain, while the competitive price falls. The static Nash price falls even more. An analyst who relied on it would forecast a price decrease of 12.4\%.

Consumers therefore receive only part of the gain that competition would give them. In the baseline we detect no net gain. Eliminating switching costs would have raised consumer surplus by 0.126 if prices had stayed at their initial level, but the higher price offsets this gain. The estimated change is $-0.007$, with a standard error of 0.007. At intermediate levels of adoption consumers as a group are even worse off than without agents. With slower learning consumers gain at every level of adoption, but full adoption raises their surplus by only 0.068, compared with 0.182 under competition. With deep Q-learning the gain is 0.127, or 70\% of the competitive gain. Here consumers obtain the direct benefit of easier switching, but not the lower prices that should come with it.

The effects are also distributed unevenly. Evaluated at average prices, when half of the customers have agents, a customer with an agent gains 0.035 per period in the baseline, while a customer without one loses 0.085, because she pays the higher price without becoming mobile. With slower learning the numbers are 0.093 and 0.025. Under competition customers without agents would benefit too, since the price falls.

The general point is that switching costs hurt consumers directly but also protect them from algorithmic collusion. A technology that removes them has a direct effect that benefits consumers and an indirect effect that depends on how prices are set. A market study that evaluates AI agents, or a switching policy, under the assumption of competitive pricing would miss the second effect.

\section{An application to retail deposits}\label{sec:deposits}

Retail deposits are a natural application. Customers rarely move, rates are posted, and both banks and depositors are beginning to use AI. The market also shows how little competition for existing customers there can be. The Federal Reserve raised its target rate twice in the second half of 2026, by a total of 50 basis points (bp), and the federal funds rate stood at 4.14\% in December. The average rate on savings accounts moved from 0.38\% in August to 0.43\% in December.\footnote{Federal Reserve Board, H.15 Selected Interest Rates, \url{https://www.federalreserve.gov/releases/h15/}, and FDIC, National Rates and Rate Caps, \url{https://www.fdic.gov/national-rates-and-rate-caps} (accessed December 27, 2026).} We first ask how large the error of the static benchmark is in this market, and then what the simulations imply for deposit rates. The ``price'' of a deposit is the spread between the federal funds rate and the deposit rate.

\subsection{How wrong is the static benchmark?}

\citet{egan2025} estimate a model of the U.S.\ deposit market in which a fraction $\phi$ of depositors is inactive in a given year and stays with its bank, while active depositors choose among banks according to a logit model with spread coefficient $-\alpha_d$. A bank with deposit share $b_i$ and share $\sigma_i$ among active depositors has demand $D_i=\phi b_i+(1-\phi)\sigma_i$. An inactive depositor behaves as if switching were prohibitively costly in that year, so inactivity plays the role that $s$ has in our model. In a symmetric steady state the static first-order condition of a bank that faces this demand gives the margin
\begin{equation}\label{eq:depstatic}
\frac{D_i}{|\partial D_i/\partial p_i|}=\frac{1}{(1-\phi)\,\alpha_d\,(1-\sigma_i)} .
\end{equation}
This is the sum of the static and the harvesting terms in their decomposition of markups. All deposits are held at some bank and an inactive depositor stays with certainty, so formula \eqref{eq:simple} applies with $r=\phi$. This is the right measure of persistence, because their estimation separates inactivity from lasting preferences. The customer-value margin is the static margin times $1-\delta\phi$.

We evaluate both margins at their estimates: $\alpha_d=387.8$ for spreads in decimals, an average market share of 16\%, and an annual discount factor of 0.9. Their account-level data imply that 92.7\% of depositors are inactive in a given year, and their estimate from all data combined is 94\%. Table~\ref{tab:depmargin} shows the result.

\begin{table}[tbp]
\centering
\caption{Deposit margins under the static and the corrected benchmark (basis points)}\label{tab:depmargin}
\small
\begin{tabular}{@{}lcc@{}}
\toprule
 & \multicolumn{2}{c}{Inactive share $\phi$}\\
\cmidrule(l){2-3}
 & 92.7\% & 94\%\\
\midrule
Static margin, equation \eqref{eq:depstatic} & 421 & 512\\
Correction factor $1-\delta\phi$ & 0.17 & 0.15\\
Customer-value margin, equation \eqref{eq:simple} & 70 & 79\\
\midrule
\emph{For comparison, from \citet{egan2025}:} & & \\
Average expected margin in the estimated dynamic model & \multicolumn{2}{c}{68}\\
Average expected margin if all depositors were active & \multicolumn{2}{c}{32}\\
Average one-year margin, 2002-2023 / 2023 & \multicolumn{2}{c}{47 / 135}\\
Average spread, federal funds rate minus deposit rate & \multicolumn{2}{c}{98}\\
\bottomrule
\end{tabular}
\begin{minipage}{0.92\textwidth}\footnotesize\smallskip
\emph{Notes:} Our calculations based on the estimates in \citet{egan2025}: spread coefficient $-387.8$, market share 16\%, discount factor 0.9. The expected margin is the constant margin that would give a bank the same franchise value as the time-varying margins it charges.
\end{minipage}
\end{table}

The static benchmark is not helpful here. It implies a competitive margin of 421 to 512 bp, far more than the average spread of 98 bp, from which banks also have to cover their costs. It is also more than three times the average margin in 2023, the highest in the sample. An analyst who estimates demand correctly, including the inertia, and then applies static first-order conditions would hardly ever find a deposit margin that looks too high. The customer-value formula gives 70 to 79 bp. This is close to the average expected margin of 68 bp that \citet{egan2025} obtain from their full dynamic model, although the formula uses only the spread coefficient, the market share, the inactive share and the discount factor.\footnote{The formula ignores the reactions of rivals. The policy function estimated by \citet{egan2025} suggests that these are weak. At a short rate of 3\%, a bank whose deposit share is 10\% larger charges a spread that is less than 1 bp lower. Taking such reactions into account changes the customer-value margins to 69 and 78 bp.} Their cost estimates presume competition, so the comparison shows how close the formula comes to a much more demanding calculation. The static first-order condition, by contrast, misses by a factor of more than six.\footnote{With so many inactive depositors, banks have an incentive to exploit them until the deposit rate reaches zero, which the first-order conditions do not capture. The equilibrium computed below takes this into account.}

\subsection{Pricing algorithms in the deposit market}

We now let algorithms compete in this market. \citet{egan2025} illustrate their estimates with a market of three identical banks, and we adopt their parameters. The inactive share is 94\%, marginal cost net of returns is $-30$ bp plus 0.69 times the short rate, and deposit rates cannot be negative. We hold the short rate at 3\%, the long-run mean in their simulations, so that margins cannot exceed 123 bp. Active depositors choose myopically, as in their baseline model. When \citet{egan2025} instead allow active depositors to look ahead, their estimates remain qualitatively similar. The competitive benchmark is again an MPE. As in \citet{egan2025}, it includes private shocks to the banks' payoffs. We choose their size such that margins vary about as much as in the data (Appendix~\ref{app:three}). AI agents shop on behalf of depositors who would otherwise be inactive. If agents take over a share $\theta$ of these cases, the inactive share falls to $94(1-\theta)\%$.

With three banks the full state space is too large for a table. Our Q-learning algorithms therefore observe a summary that a bank could easily monitor, namely its own deposit share, its own last margin and the mean of its rivals' last margins. Deep Q-learning uses the deposit shares and last margins of all banks.

\begin{table}[tbp]
\centering
\caption{Deposit margins and AI agents in a market with three banks (basis points)}\label{tab:deposits}
\small
\begin{tabular}{@{}ccccccc@{}}
\toprule
Agents & Inactive & Static & Competition & \multicolumn{2}{c}{Q-learning} & Deep\\
\cmidrule(lr){5-6}
$\theta$ & share (\%) & Nash & (MPE) & $\alpha=0.15$ & $\alpha=0.05$ & Q-learning\\
\midrule
0.00 & 94 & 122 & 110 & 111 & 116 & 120 \\
 & & & & (1.3) & (1.6) & (0.5) \\
0.25 & 70 & 114 & 86 & 100 & 107 & 78 \\
 & & & & (0.3) & (2.9) & (3.7) \\
0.50 & 47 & 82 & 67 & 70 & 72 & 73 \\
 & & & & (0.5) & (0.5) & (4.3) \\
0.75 & 24 & 53 & 48 & 58 & 61 & 54 \\
 & & & & (0.5) & (1.3) & (1.9) \\
1.00 & 0 & 39 & 39 & 57 & 56 & 48 \\
 & & & & (0.8) & (0.7) & (1.0) \\
\midrule
\multicolumn{2}{@{}l}{Gain to depositors, $\theta=0$ to 1} & 83 & 71 & 54 & 60 & 73 \\
 & & & & (1.5) & (1.8) & (1.2) \\
\bottomrule
\end{tabular}
\begin{minipage}{0.88\textwidth}\footnotesize\smallskip
\emph{Notes:} Average margins weighted by deposits. One basis point corresponds to one dollar per year for a balance of \$10{,}000. The gain to depositors is the reduction in the margin, that is, the additional interest they receive. At least 12 sessions per cell for Q-learning and 8 for deep Q-learning; standard errors in parentheses. The step of the price grid is 5 bp.
\end{minipage}
\end{table}

Table~\ref{tab:deposits} shows three things. First, as long as depositors are inactive, margins are high with or without algorithms. Competing banks exploit inactive depositors, and the competitive margin of 110 bp is not far from the ceiling of 123 bp, at which deposits earn nothing. Algorithms add 1 to 10 bp. In sleepy markets there is little left for algorithms to gain, which mirrors the finding for high switching costs in Section~\ref{sec:results}. The ceiling also binds the static benchmark, which would otherwise be far higher (Table~\ref{tab:depmargin}). At 122 bp it is so close to the highest feasible margin that it could hardly ever reveal an overcharge. The static margin exceeds all algorithmic margins as long as agents handle no more than half of the cases.

Second, AI agents reduce margins, but with Q-learning a large reduction requires more agents. Under competition the margin is only 86 bp when agents take over a quarter of the cases, because it no longer pays to exploit those who remain inactive. With Q-learning it is still 100 to 107 bp, and with deep Q-learning it is 78 bp.

Third, the overcharge is much larger when all depositors have agents than when none have. Without agents it is between 1\% and 9\% of the competitive margin. When agents shop for all depositors, the competitive margin is 39 bp, but the algorithms charge between 48 and 57 bp, which is 21\% to 45\% more. At intermediate levels of adoption margins also exceed the competitive level, except those of deep Q-learning at $\theta=0.25$. Depositors still gain a great deal in absolute terms, 54 to 73 bp compared with 71 bp under competition. The gain with deep Q-learning exceeds the competitive one only because its margins are higher to begin with.

As in the duopoly, we also train a single Q-learning algorithm against rivals that play the competitive strategy. When all depositors are active it charges 39 bp on average, compared with 41 bp in the MPE, so the overcharge at full adoption results from the interaction of algorithms. When many depositors are inactive, however, the single algorithm also charges somewhat more than the MPE, 112 bp compared with 110 bp at $\theta=0$ and 79 bp compared with 74 bp at $\theta=0.5$ (unweighted averages). In these markets small payoff shocks lead to a wide range of margins even in the MPE, which suggests that exploiting inactive depositors and attracting active ones are almost equally profitable. The effect of the interaction is therefore clearest at full adoption, where a single algorithm prices at the competitive level.

These results are predictions that can be tested once data on the use of pricing algorithms by individual banks become available. We return to such a test in the conclusion.

\section{Robustness}\label{sec:robust}

Table~\ref{tab:robust} varies the training, the parameters of the algorithms, the market and the learning rule, and Appendix~\ref{app:design} varies what the algorithms observe. For each variant Table~\ref{tab:robust} reports the overcharge without and with switching costs and the effect of eliminating them. Three findings hold throughout.

\begin{table}[p]
\centering
\caption{Robustness}\label{tab:robust}
\footnotesize
\setlength{\tabcolsep}{3pt}
\begin{tabular}{@{}lccccccccc@{}}
\toprule
 & & \multicolumn{2}{c}{Overcharge (\%)} & \multicolumn{2}{c}{At $s=0.5$ (\%)} & \multicolumn{4}{c}{Eliminating switching costs}\\
\cmidrule(lr){3-4}\cmidrule(lr){5-6}\cmidrule(l){7-10}
 & Ses- & $s=0$ & $s=0.5$ & Sessions & Gain from & \multicolumn{2}{c}{Price (\%)} & \multicolumn{2}{c}{Consumer surplus}\\
\cmidrule(lr){7-8}\cmidrule(l){9-10}
Variant & sions & & & $\le p^S$ & best resp. & Algo. & MPE & Algo. & MPE\\
\midrule
Baseline & 60 & 16.7 & 2.7 & 98 & 11.9 & 9.5 & $-$3.7 & $-$0.007 & 0.182 \\
 & & (0.4) & (0.4) & & & (0.5) & & (0.007) & \\
Training: $\nu=74$ & 60 & 13.5 & 1.4 & 95 & 24.2 & 7.8 & $-$3.7 & 0.016 & 0.182 \\
 & & (0.4) & (0.4) & & & (0.6) & & (0.008) & \\
Training: $\nu=296$ & 60 & 15.5 & 2.3 & 100 & 13.5 & 8.8 & $-$3.7 & 0.003 & 0.182 \\
 & & (0.3) & (0.3) & & & (0.5) & & (0.006) & \\
Training: $\nu=4{,}741$ & 6 & 17.8 & 0.9 & 100 & 16.2 & 12.4 & $-$3.7 & $-$0.044 & 0.182 \\
 & & (0.7) & (0.9) & & & (1.2) & & (0.015) & \\
Learning rate $\alpha=0.02$ & 10 & 12.4 & 6.5 & 80 & 0.1 & 1.6 & $-$3.7 & 0.097 & 0.182 \\
 & & (0.3) & (1.1) & & & (1.1) & & (0.014) & \\
Learning rate $\alpha=0.05$ & 40 & 17.2 & 8.9 & 78 & 0.3 & 3.6 & $-$3.7 & 0.068 & 0.182 \\
 & & (0.3) & (0.2) & & & (0.3) & & (0.004) & \\
Learning rate $\alpha=0.30$ & 15 & 10.7 & $-$3.5 & 100 & 30.2 & 10.4 & $-$3.7 & $-$0.011 & 0.182 \\
 & & (0.6) & (0.4) & & & (0.8) & & (0.011) & \\
Wider price range & 15 & 16.0 & 5.0 & 100 & 3.4 & 6.4 & $-$3.7 & 0.033 & 0.182 \\
 & & (0.5) & (0.4) & & & (0.6) & & (0.008) & \\
Customer base: $K=10$ & 15 & 16.2 & $-$1.7 & 100 & 20.9 & 14.8 & $-$2.8 & $-$0.072 & 0.171 \\
 & & (0.7) & (0.5) & & & (0.9) & & (0.011) & \\
Customer base: $K=25$ & 15 & 16.6 & 7.5 & 87 & 8.2 & 4.4 & $-$3.8 & 0.058 & 0.183 \\
 & & (1.0) & (0.6) & & & (1.0) & & (0.014) & \\
Discount factor $\delta=0.90$ & 15 & 14.0 & 4.9 & 86 & 3.9 & 4.0 & $-$4.2 & 0.065 & 0.189 \\
 & & (0.7) & (0.7) & & & (0.9) & & (0.013) & \\
Discount factor $\delta=0.98$ & 15 & 20.0 & 2.3 & 100 & 25.1 & 13.4 & $-$3.4 & $-$0.060 & 0.178 \\
 & & (0.4) & (0.9) & & & (1.0) & & (0.013) & \\
Differentiation $\mu=0.35$ & 15 & 12.6 & 0.6 & 100 & 13.3 & 13.3 & 1.3 & $-$0.013 & 0.147 \\
 & & (0.4) & (0.6) & & & (0.8) & & (0.009) & \\
Asymmetric cost $c_2=1.1$ & 15 & 16.4 & 5.4 & 100 & 7.4 & 7.6 & $-$2.6 & 0.013 & 0.164 \\
 & & (0.6) & (0.6) & & & (0.8) & & (0.010) & \\
Boltzmann exploration & 15 & 9.2 & 6.7 & 87 & 12.1 & $-$1.5 & $-$3.7 & 0.145 & 0.182 \\
 & & (0.4) & (0.7) & & & (0.8) & & (0.011) & \\
Synchronous updating & 15 & 5.8 & 4.7 & 100 & 0.2 & $-$2.7 & $-$3.7 & 0.163 & 0.182 \\
 & & (0.4) & (0.7) & & & (0.7) & & (0.011) & \\
Deep Q-learning, 32 units & 20 & 6.6 & 2.8 & 100 & 1.6 & $-$0.1 & $-$3.7 & 0.127 & 0.182 \\
 & & (0.9) & (0.8) & & & (1.1) & & (0.016) & \\
Deep Q-learning, 64 units & 10 & 7.7 & 3.3 & 100 & 0.4 & 0.4 & $-$3.7 & 0.123 & 0.182 \\
 & & (2.0) & (0.5) & & & (1.9) & & (0.026) & \\
\bottomrule
\end{tabular}
\begin{minipage}{0.99\textwidth}\footnotesize\smallskip
\emph{Notes:} Each variant differs from the baseline ($\nu=1{,}185$, $\alpha=0.15$) only as indicated. Sessions are per value of $s$; standard errors in parentheses. Overcharges are relative to the MPE of the respective model. ``Sessions $\le p^S$'' is the share of the sessions with an overcharge in which the price does not exceed the static Nash price. ``Gain from best resp.''\ is the average over firms and sessions, as in Table~\ref{tab:sources}. The last four columns show the change from $s=0.5$ to $s=0$. For $\mu=0.35$ the higher switching cost is $s=0.7$ and prices lie on $[1.40,2.24]$; the wider range has 23 prices on $[1.00,2.10]$, which leaves the grid step unchanged, and $\nu=296$. With Boltzmann exploration (also $\nu=296$), prices are chosen with logit probabilities whose temperature declines over time. Deep Q-learning is described in Section~\ref{sec:deep}; its variants differ in the number of units per layer. With synchronous updating the algorithm knows the demand system, updates all prices in every period, and conditions on last period's prices and the base.
\end{minipage}
\end{table}

First, the overcharge falls with the switching cost in every variant. It is between 6\% and 20\% without switching costs and between $-$4\% and 9\% with them. The size of the decline depends on the algorithm. It is smallest for designs that support only modest overcharges in the first place.

Second, the static benchmark hides most overcharges when switching costs are high. Among sessions with an overcharge at the higher switching cost, the share that would pass the static test is never below 78\%.

Third, consumers gain less from the elimination of switching costs when algorithms set prices than when firms compete. Under competition consumer surplus rises by 0.15 to 0.19. With algorithms the change is smaller in every variant, and in three of them it is significantly negative.

The effect on the algorithmic price itself is less uniform. In the 14 variants in which algorithms explore at random and update only the price they charged, as in most of the literature, eliminating switching costs raises the price. The increase ranges from 2\% to 15\%, and only for the lowest learning rate is it statistically insignificant. Consumers obtain at most 53\% of the competitive gain. The other four variants differ. With deep Q-learning the price hardly changes, and with Boltzmann exploration and synchronous updating it falls by 1.5\% and 2.7\%, still less than the 3.7\% decrease under competition. In these variants the overcharge without switching costs is much lower than in the baseline, between 6\% and 9\%, so mobile customers have less to lose. Consumers then obtain between 67\% and 89\% of the competitive gain. Whether easier switching raises algorithmic prices or merely keeps them from falling thus depends on how much algorithms are able to overcharge mobile customers.

The table also helps to explain why the learned strategies are far from best responses when switching costs are high. The average gain from a best response at $s=0.5$ falls from 30.2\% at $\alpha=0.30$ to 11.9\% in the baseline and 0.1\% at $\alpha=0.02$, whereas four times as much training does not lower it. As Section~\ref{sec:alpha} explains, this points to noise in the estimates of fast learners. The grid for the customer base tells the same story. A finer grid means that the base moves with less noise, since the standard deviation of the draw in Section~\ref{sec:model} is $0.5/(K-1)$. At $s=0.5$ the overcharge is $-$1.7\% for $K=10$, 2.7\% for $K=15$ and 7.5\% for $K=25$. These results also suggest that experiments with the learning rate that is standard in the literature understate how much algorithms can overcharge in markets with high switching costs. The overcharge at $s=0.5$ is $-$3.5\% for $\alpha=0.30$ and 2.7\% in the baseline, but 8.9\% for $\alpha=0.05$ and 6.5\% for $\alpha=0.02$.

The overcharge and its decline also do not depend on the assumption that customers are myopic. We repeat the simulations for customers with a discount factor of $\delta_c=0.95$ who expect the firms to charge the Markov perfect prices of Section~\ref{sec:forward} (20 sessions per case). With $\alpha=0.15$ the algorithms overcharge by 12.0\% at $s=0.3$ and 5.2\% at $s=0.5$, and with $\alpha=0.05$ by 13.5\% and 7.5\%, with standard errors of at most 0.5. Without switching costs, where looking ahead makes no difference, the overcharge is 16.7\% and 17.2\%. The overcharge thus again declines as switching costs rise. The static price exceeds the competitive price by about six percent in these cases, less than with myopic customers. It therefore understates the overcharge by a similar amount but hides it completely in fewer sessions. With $\alpha=0.15$ and $s=0.5$ the static test clears 75\% of the sessions with an overcharge, but in the other three cases the overcharge is large enough to be detected in every session.

Appendix~\ref{app:three} extends the baseline model to three firms. The main result becomes stronger. The static benchmark errs by more than in the duopoly, and with all three algorithms every session with an overcharge at the higher switching cost would pass the static test. The overcharge is again smaller on average when switching costs are high. What becomes weaker is the effect of easier switching. Algorithms overcharge mobile customers less than in the duopoly, so consumers obtain between 66\% and 89\% of the competitive gain, depending on the algorithm.

\section{Implications for competition policy}\label{sec:policy}

\emph{Screening.} Competition authorities that screen for algorithmic collusion need a competitive benchmark. In practice this often means estimating demand, computing the margins implied by static profit maximization, and comparing them with observed margins. The results show that this approach is biased toward acquittal in markets with switching costs. Static margins are high in such markets because current demand is inelastic, but competing firms would not charge them, since they value future customers. The bias is not confined to duopolies. In our model it is larger with three firms than with two. The correction in Section~\ref{sec:correction} requires one additional number in its simplest form, the persistence of customers, which can be estimated from data on switching once lasting preferences are accounted for. An estimate that mistakes lasting preferences for switching costs makes the corrected benchmark too low, not too high. Prices above the static benchmark are above the competitive level. Prices between the two simple benchmarks call for a closer look with a dynamic model.

\emph{Interpreting responses.} Evidence that a firm's algorithm responds to a price cut by lowering its own price is weak evidence of collusion when customers face switching costs, because the same response is part of competition. The informative quantity is the size of the response relative to the competitive one. With switching costs of 0.3 or more, the responses of the Q-learning algorithms exceed the competitive ones by a factor of more than two, but those of deep Q-learning only by a factor of 1.3 to 2.9. The same logic applies to audits in which an authority has access to the algorithm and can test it in a simulated market. The simulation should include the dynamics of the customer base. Such access also permits a sharper test, which is to change the past prices that the algorithm observes while holding the customer base fixed (Section~\ref{sec:response}). A competitive strategy does not respond to this change. If an algorithm does respond, the authority can go on to ask how much more a rival would gain from undercutting if its price were not observed.

\emph{Policies that make switching easier.} Number portability, account switching services, data portability and open banking are meant to lower switching costs, and AI agents may turn out to be the most effective instrument of this kind. In markets where prices are set by learning algorithms, such policies may make it easier for the algorithms to coordinate, and consumers then receive only part of the intended benefit, or none of it. Easier switching and oversight of algorithms are therefore complements, because consumers gain more from easier switching when prices are competitive. The benefits of consumer mobility are also more secure under market designs that make algorithmic coordination harder, such as the platform rules studied by \citet{johnson2023}.

\section{Conclusion}\label{sec:conclusion}

Switching costs are a basic feature of many of the markets in which algorithms are beginning to set prices. This paper shows that they matter for how algorithmic pricing should be assessed. When customers face switching costs, the static Nash price exceeds the competitive price and a competitive firm responds to being undercut by cutting its own price, so the two standard tests for algorithmic collusion fail. Learning algorithms overcharge relative to the correct benchmark, but less so when switching costs are higher. As a consequence, consumers gain less from AI agents that free them from switching costs when algorithms set prices than they would under competition. How large these effects are depends on the design of the algorithms.

Several extensions seem promising. In the model, consumers have no lasting preference for either firm, and firms charge new and existing customers the same price. Introductory offers would allow firms to separate investing from harvesting. \citet{chen1997} shows in a two-period model that when firms can offer discounts to their rivals' customers, prices in the mature market do not depend on market shares. This suggests that the competitive response to being undercut, which arises because the rival has lost customers, may be weaker or even absent when such offers are possible. In the case of deposits, \citet{egan2025} find that allowing for such offers does not materially change their conclusions about the role of inactive depositors, but how pricing algorithms would use them is an open question. The most important next step is a test with data on individual firms. The results suggest what to look for. After firms adopt pricing algorithms, margins should rise relative to a dynamic benchmark, and more so where customers are mobile. When switching becomes easier, margins should remain above the new competitive level where pricing is automated. Branch-level deposit rates would allow such a test if they could be combined with information on when banks adopted pricing software. Such information is not publicly available for most banks, but as in \citet{assad2024} adoption might be inferred from breaks in pricing behavior.

\section*{Declaration of generative AI and AI-assisted technologies in the manuscript preparation process}
During the preparation of this work the authors used Claude (Anthropic) and ChatGPT (OpenAI) to assist with writing, coding, and derivation tasks. After using these tools, the authors reviewed and edited the content as needed and take full responsibility for the content of the published article.

{\singlespacing\setlength{\bibsep}{6pt}
\bibliographystyle{aer-full}
\bibliography{refs}}
\clearpage
\appendix
\numberwithin{equation}{section}
\numberwithin{table}{section}
\section{Proofs}\label{app:proofs}

\noindent\textbf{Proof of Proposition~\ref{prop:level}.}
Let $\sigma=s/\mu$ and index grid points by $b_k=(k-1)/(K-1)$, $k=1,\dots,K$. A symmetric MPE is a pair of vectors, prices $p_k$ and values $V_k$ for firm 1, with firm 2 charging $p_{K+1-k}$ at $b_k$. Write $\hat V(x)=\sum_j\omega_j(x)V_j$ for the expected continuation value when the mean of the next base is $x$, where $\omega_j$ are the B-spline weights. These weights are continuously differentiable and, for $x\in[\tfrac{1}{2(K-1)},1-\tfrac{1}{2(K-1)}]$, reproduce affine functions: $\sum_j\omega_j(x)(\alpha_0+\alpha_1 b_j)=\alpha_0+\alpha_1x$.

\emph{Step 1: the equilibrium at $\sigma=0$.} When $\sigma=0$ demand does not depend on $b$. If the rival charges $p^N$ in every state and continuation values are constant, firm 1's problem is static. Its profit is strictly quasi-concave in its own price with the unique maximizer $p^N$, where $(p^N-c)(1-q)=\mu$. So $p_k=p^N$ and $V_k=(p^N-c)q/(1-\delta)$ solve the equilibrium conditions. The mean of the next base is $\beta=q+q_0b\in[q,1-q]$, which lies in the region where the weights reproduce affine functions because $q>1/[2(K-1)]$.

\emph{Step 2: the linearized system.} Collect the first-order conditions
\begin{equation}\label{eq:foc}
F_k\equiv D_1+(p_k-c)\frac{\partial D_1}{\partial p_1}+\delta\,\hat V'(\beta_k)\frac{\partial\beta_k}{\partial p_1}=0
\end{equation}
and the value equations $V_k=(p_k-c)D_1+\delta\hat V(\beta_k)$. At $\sigma=0$, $\partial D_1/\partial p_1=-q(1-q)/\mu$, $\partial D_1/\partial p_2=q^2/\mu$ and $\partial\beta_k/\partial p_1=-(q/\mu)\,g_k$ with $g_k=1-q-q_0b_k>0$. Let $\kappa=q^2/(1-q)$, which is below $\tfrac12$ because $q<\tfrac12$. Consider perturbations $x_k$ of prices and $y_k$ of values. Because $\hat V'=0$ at the solution, the derivative of $F_k$, multiplied by $\mu/q$, is
\begin{equation}\label{eq:lin1}
-x_k+\kappa x_{K+1-k}-\delta\,g_k\sum_j\omega_j'(\beta_k)y_j ,
\end{equation}
and, using the envelope condition, the derivative of the value equation is
\begin{equation}\label{eq:lin2}
y_k-\kappa_0\,x_{K+1-k}-\delta\sum_j\omega_j(\beta_k)y_j ,\qquad \kappa_0=(p^N-c)\,q^2/\mu=\kappa .
\end{equation}
The matrix of this linear system is affine in $\delta$, so its determinant is a polynomial in $\delta$. At $\delta=0$, \eqref{eq:lin1} gives $x_k=\kappa x_{K+1-k}=\kappa^2x_k$, hence $x=0$, and then \eqref{eq:lin2} gives $y=0$. The determinant is therefore nonzero at $\delta=0$ and vanishes for at most finitely many $\delta$. For every other $\delta$, the implicit function theorem gives a locally unique solution $(p(\sigma),V(\sigma))$ near $\sigma=0$ that is differentiable at $\sigma=0$. (The second derivatives of the weights are discontinuous at finitely many points, but they enter multiplied by differences in $V_k$, which vanish at $\sigma=0$, so the system is strictly differentiable there, which suffices.) The payoff at $\sigma=0$ has a unique global maximizer with a strictly negative second derivative, and payoffs are continuous in $\sigma$ uniformly over a compact set of prices that contains all best responses, so all global maximizers are close to $p^N$ for small $\sigma$. The payoff is strictly concave there, because for given $K$ the second derivatives of the weights are bounded and multiply differences in $V_k$ that vanish. The solution of the first-order conditions is therefore the unique global best response, and so constitutes an MPE.

\emph{Step 3: the expansion.} To first order in $\sigma$, evaluated at common price $p^N$,
\begin{equation}
D_1=q+\sigma q\,(b-1+q),\qquad \frac{\partial D_1}{\partial p_1}=-\frac{q}{\mu}\Big[(1-q)+q_0\,\sigma\,(b-1+q)\Big],\qquad \frac{\partial\pi_1}{\partial b}=(p^N-c)\,q\,\sigma .
\end{equation}
Try the affine solution $p(b)=p^N+\sigma(\rho_0+\rho b)$ and $V(b)=v_0+\sigma w b$ on the grid. Because the weights reproduce affine functions, $\hat V'=\sigma w$ at every $\beta_k$. Dividing \eqref{eq:foc} by $q\sigma$ and multiplying by $\mu$ gives, for all $b$,
\begin{equation}\label{eq:affine}
-(\rho_0+\rho b)+\kappa\,(\rho_0+\rho(1-b))+\frac{\mu q}{1-q}\,(b-1+q)-\delta w\,(1-q-q_0b)=0 .
\end{equation}
Comparing the coefficients on $b$ in the value equation and using the envelope condition gives
\begin{equation}\label{eq:w}
w\,(1-\delta q_0)=\frac{\mu q}{1-q}-\kappa\rho .
\end{equation}
The coefficients on $b$ in \eqref{eq:affine} require $\rho(1+\kappa)=\mu q/(1-q)+\delta q_0w$. Combined with \eqref{eq:w}, this yields
\begin{equation}
\rho=w=\frac{\mu q/(1-q)}{1-\delta q_0+\kappa}=\mu\psi .
\end{equation}
Since $\sigma=s/\mu$, the slopes of $p$ and $V$ in $b$ are both $\psi s$. Evaluating \eqref{eq:affine} at $b=\tfrac12$, and noting that $q-\tfrac12=-q_0/2$, gives
\begin{equation}
\Big(\rho_0+\frac{\rho}{2}\Big)(1-\kappa)=-\frac{\mu q\,q_0}{2(1-q)}-\frac{\delta\mu\psi}{2}.
\end{equation}
With $1-\kappa=(1-q-q^2)/(1-q)$ this is $\Lambda^M$ in \eqref{eq:lambda}. The affine functions satisfy the linearized system at every grid point because the weights reproduce affine functions at $\beta_k$, so by uniqueness they are the first-order expansion of the equilibrium. The static case is $\delta=0$, which gives $\Lambda^S$, and $\Lambda^M<\Lambda^S$ because $\delta\psi>0$. In both cases the average price of the two firms, $[p(b)+p(1-b)]/2$, equals $p(\tfrac12)$ to first order for every $b$, so the long-run averages are as stated. \hfill$\square$

\medskip\noindent\textbf{Proof of Corollary~\ref{cor:gap}.} Subtract the two expressions in \eqref{eq:lambda}. The denominator is positive because $q<\tfrac12$ implies $q+q^2<\tfrac34$. \hfill$\square$

\medskip\noindent\textbf{Proof of Proposition~\ref{prop:response}.} By \eqref{eq:policy}, firm 2 charges $p(1-b)=p^N+s[\Lambda^M-\psi(b-\tfrac12)]+o(s)$, so a change in the expected base of $\Delta b_t$ changes its expected price by $-s\psi\Delta b_t+o(s)$. It remains to compute $\Delta b_t$ at $s=0$. From \eqref{eq:law}, $\beta=b(1-q_2)+(1-b)q_1$ when $s=0$, so at $b=\tfrac12$ the cut changes the mean of the next base by $\tfrac12(q_1-q_2)$ evaluated at $(p^N-\eta,p^N)$, which is positive. By the condition on $\eta$ this mean lies in the region where the weights reproduce affine functions, so the expected base equals it. In later periods both firms charge $p^N$ up to terms of order $s$, and a deviation in the base is carried over with factor $\partial\beta/\partial b=1-2q=q_0$. Hence $\Delta b_t=\Delta b(\eta)\,q_0^{t-1}+O(s)$. \hfill$\square$

\medskip\noindent\textbf{Proof of Proposition~\ref{prop:bracket}.} By definition $p^V$ is a fixed point of \eqref{eq:margin} at $b=\tfrac12$ and $p_1=p_2$. We first derive \eqref{eq:margin} and then expand the fixed point in $s$. If the rival's price is constant, the envelope theorem applied to the firm's dynamic program gives $V'(b)=m\,\partial D_1/\partial b+\delta V'(\beta)\,\partial\beta/\partial b$. In a steady state $V'=m\,(\partial D_1/\partial b)/(1-\delta\,\partial\beta/\partial b)$, and the first-order condition $D_1+m\,\partial D_1/\partial p_1+\delta V'\,\partial\beta/\partial p_1=0$ yields \eqref{eq:margin}. At $b=\tfrac12$ and to first order in $\sigma$, Step 3 of the proof of Proposition~\ref{prop:level} gives $\partial D_1/\partial b=\sigma q$, and $\partial\beta/\partial b=q_0$ at $\sigma=0$. Since $p^N-c=\mu/(1-q)$, this implies $V'=\sigma\mu\psi^V=s\psi^V$ with $\psi^V=q/[(1-q)(1-\delta q_0)]$. The remaining steps are those of the proof of Proposition~\ref{prop:level} at $b=\tfrac12$, with $w=\mu\psi$ replaced by $\mu\psi^V$. This gives $\Lambda^V$. The ordering follows from $\delta>0$, $\psi^V>\psi>0$ and $q+q^2<1$. \hfill$\square$

\medskip\noindent\textbf{Proof of Proposition~\ref{prop:forward}.} Add to the system in the proof of Proposition~\ref{prop:level} the unknowns $W_k$ and the equations \eqref{eq:W}, with $Y_k=\delta_c\sum_j\omega_j(\beta_k)W_j$ in place of $\delta_c\mathbb{E}[W(b')]$. Demand and $\beta_k$ now depend on $Y_k$ as well, with $\beta_k$ determined jointly with $Y_k$, which is well defined for small $W$. At $\sigma=0$ the equilibrium is as before, with $W=0$. We linearize \eqref{eq:W} at this point. Since both firms charge $p^N$ and $s=Y_k=0$, the numerator and the denominator of the fraction are equal and depend on each price in the same way, so the derivatives with respect to $p_1$ and $p_2$ are zero. The derivative with respect to $s$ is zero for the same reason, and the derivative of the logarithmic term with respect to $Y_k$ is $-2q$. A perturbation $z$ of $W$ therefore satisfies
\begin{equation}
z_k=q_0\,\delta_c\sum_j\omega_j(\beta_k)z_j ,
\end{equation}
without any term in prices, values or $\sigma$. The weights are nonnegative and sum to one, and $q_0\delta_c<1$, so the only solution is $z=0$. The linear system is thus block triangular. It is nonsingular if and only if the system \eqref{eq:lin1}-\eqref{eq:lin2} is, and in its solution $W=o(\sigma)$. The effective switching costs of the two groups are therefore $s+o(s)$, the first-order conditions and value equations coincide with those for myopic customers up to terms of order $o(s)$, and prices and values have the same first-order expansions. The argument for global optimality in Step 2 applies because $W$ is uniformly small. The proofs of Propositions~\ref{prop:response} and~\ref{prop:bracket} use only demand to first order in $s$ and these expansions, so they carry over as well.

The leading term of $W$ can also be computed. By \eqref{eq:policy} the prices of the two firms differ by $2\psi s(b-\tfrac12)+o(s)$, and at $s=0$ the probabilities of buying from firms 1 and 2 then differ by $-2q\psi s(b-\tfrac12)/\mu+o(s)$. When $W=0$, the logarithmic term in \eqref{eq:W} is zero at $s=0$ for any prices, and its derivative with respect to $s$ at given prices is this difference in probabilities. The term therefore equals $-2q\psi s^2(b-\tfrac12)/\mu+o(s^2)$. Since $\sum_j\omega_j(\beta_k)(b_j-\tfrac12)=q_0(b_k-\tfrac12)$ at $s=0$, it follows that
\begin{equation}\label{eq:W2}
W(b)=-\frac{2q\,\psi}{\mu\,(1-\delta_cq_0^2)}\,\big(b-\tfrac12\big)\,s^2+o(s^2).
\end{equation}
Being attached to the larger firm is a disadvantage, because this firm charges more, but only one of second order. \hfill$\square$

\section{Numerical methods}\label{app:numerics}

\emph{Benchmarks.} The MPE is computed by iterating on best responses and values. In each iteration, and for each firm and state, we maximize the right-hand side of \eqref{eq:bellman} by a grid search over $[0,3]$ followed by golden-section search, so best responses are global. Prices are updated with a damping factor that starts at one half and declines after 300 iterations. We stop when the largest change in best-response prices and scaled values falls below $10^{-8}$ or after 4{,}000 iterations, when it is below $10^{-7}$ in every case. The baseline uses $K=15$ points for the customer base. We recompute each equilibrium from starting prices of 1.05 and 2.6 in addition to 1.5. The largest difference in any state across starting points is $2\times10^{-7}$ in the baseline. The long-run average price changes by at most 0.003 when $K=25$. With symmetric firms, all equilibria reported in the paper are symmetric. With $K=40$ and $s\ge 0.4$ the iteration can also settle on slightly asymmetric equilibria, whose average price differs from that of the symmetric equilibrium by less than 0.003. Averages are taken over the stationary distribution of the base. The joint profit maximum is computed by value iteration. With forward-looking customers we iterate on \eqref{eq:W} together with prices and values, so that customers expect the prices of the benchmark in question, and solve for the consistent next base at every price pair.

The closed forms in Section~\ref{sec:theory} can be checked against the numerical solution. At the baseline parameters $q=0.471$ and $\psi=0.653$, so Propositions~\ref{prop:level} and~\ref{prop:bracket} predict $dp^M/ds=-0.579$, $dp^S/ds=-0.044$ and $dp^V/ds=-0.817$ at $s=0$. At $s=0.0025$ the numerical counterparts are $-0.575$, $-0.040$ and $-0.813$, and the slopes of the equilibrium price and value functions, divided by $s$, are both $0.653$. The matrix in Step 2 of the proof is nonsingular at the baseline.

\emph{Learning.} Following \citet{calvano2020}, the initial Q-matrix is the discounted profit that a firm would earn if its rival chose prices uniformly at random. Each session is trained for $10/\lambda$ periods, where $\lambda$ is the rate at which exploration decays, so that the exploration probability at the end is below $10^{-4}$. We then freeze the strategies and compute averages over 100{,}000 further periods. A session is counted as converged if neither firm's strategy changed in any state during the last 100{,}000 training periods. All averages include the sessions that do not converge.

\emph{Deep Q-learning.} The inputs of the network are the firm's own share of the customer base, its own last price and the rival's last price, each scaled to $[-1,1]$. The two hidden layers have 32 rectified linear units each. Profits are standardized with the mean and standard deviation they would have under uniformly random prices. The network is trained by the Adam algorithm on the Huber loss with batches of 64, a replay buffer of 20{,}000 periods and a target network that is replaced every 1{,}000 periods. The step size is $10^{-3}$ and falls linearly to zero over the 1.5 million periods. Exploration decays exponentially from 1 to $e^{-7}$. We chose these settings so that the learned strategies are close to best responses, whatever the resulting price. In test runs at $s=0.5$ the average gain from a best response was 3\% with the chosen settings, 11\% with a step size of $3\times10^{-4}$, 18\% with a step size of $3\times10^{-3}$, and 3\% with a step size of $3\times10^{-4}$ and a buffer of 200{,}000 periods. Table~\ref{tab:robust} includes results for a network with 64 units per layer.

\emph{Best-response gains.} For each session and firm, we solve the dynamic program of a firm that faces the rival's frozen strategy, on the full state space of the customer base and last period's prices, and compare its value with the value of the learned strategy. The comparison is averaged over the states visited on the equilibrium path. This is the analogue of the Q-loss in \citet{calvano2020}, but it is computed exactly.

\section{What the algorithms observe}\label{app:design}

Table~\ref{tab:design} varies the information that the baseline algorithms use. Algorithms that see only past prices, and not the customer base, overcharge more than the baseline algorithms, 15.3\% rather than 8.5\% at $s=0.3$ and 6.7\% rather than 2.7\% at $s=0.5$. At $s=0$ this is the design of \citet{calvano2020}, and the profit gain of 0.79 is close to theirs. Algorithms that see only the customer base overcharge even more. For both designs the overcharge again falls substantially as switching costs rise.

Algorithms that see only the base cannot condition on past prices, so punishments of the usual kind are impossible and their high prices must have a different origin. Earlier work reached the same conclusion for algorithms without memory in markets without switching costs. Such algorithms can lock into high prices because they experiment at the same time and are slow to discover profitable deviations \citep{banchio2023,abadalambin2023,abada2024survey}. The fourth row shows that this lock-in is fragile when customers have memory. Algorithms that observe nothing overcharge by almost 30\% at $s\le 0.1$, but price slightly \emph{below} the competitive level from $s=0.2$ on. These algorithms cannot track the customer base, so their estimates confound the effect of a price with the state in which it was tried, and about a third of the sessions do not converge. The comparison shows that algorithms without any information no longer overcharge once switching costs are moderate.

\begin{table}[tbp]
\centering
\caption{Overcharge (\%) by algorithm design}\label{tab:design}
\small
\begin{tabular}{@{}lccccccc@{}}
\toprule
 & \multicolumn{7}{c}{Switching cost $s$}\\
\cmidrule(l){2-8}
Algorithm observes & 0 & 0.1 & 0.2 & 0.3 & 0.4 & 0.5 & 0.6\\
\midrule
Base and last prices (baseline) & 16.7 & 15.1 & 10.9 & 8.5 & 4.1 & 2.7 & $-$0.1 \\
 & (0.4) & (0.5) & (0.5) & (0.4) & (0.4) & (0.4) & (0.4) \\
Last prices only & 18.1 & 18.6 & 18.5 & 15.3 & 11.4 & 6.7 & 2.9 \\
 & (0.3) & (0.3) & (0.4) & (0.4) & (0.4) & (0.4) & (0.3) \\
Base only & 25.4 & 27.1 & 26.1 & 24.0 & 19.2 & 14.4 & 10.5 \\
 & (0.3) & (0.4) & (0.4) & (0.3) & (0.3) & (0.3) & (0.4) \\
Nothing & 27.0 & 28.4 & $-$2.9 & $-$3.7 & $-$5.5 & $-$6.5 & $-$8.6 \\
 & (0.4) & (0.4) & (0.1) & (0.1) & (0.2) & (0.2) & (0.2) \\
Base only, synchronous updating & 3.0 & 2.8 & 2.0 & 2.0 & 2.3 & 0.2 & 0.8 \\
 & (0.1) & (0.1) & (0.3) & (0.3) & (0.3) & (0.4) & (0.1) \\
\bottomrule
\end{tabular}
\begin{minipage}{0.97\textwidth}\footnotesize\smallskip
\emph{Notes:} Average overcharge relative to the MPE in percent; standard errors in parentheses. 100 sessions per cell, except 60 in the first and last row. The exploration rate is adjusted to the size of the state space. With synchronous updating the algorithm updates all prices in every period, using the demand system and the rival's observed price.
\end{minipage}
\end{table}

The last row concerns algorithms that know the demand system. \citet{asker2022,asker2024} show that Q-learning leads to the static Nash price when the algorithm updates the value of all prices in every period, using its knowledge of demand to compute what it would have earned. Here the state is payoff-relevant, and the analogous procedure is closely related to the stochastic algorithm that \citet{pakes2001} use to compute Markov perfect equilibria. These algorithms settle within 3.0\% of the Markov perfect price at every switching cost, although the static Nash price is up to 10\% above it. The remaining difference is comparable to the step of the price grid. Informed algorithms thus select the MPE rather than the static Nash equilibrium, which supports its use as the competitive benchmark.

\section{More than two firms}\label{app:three}

\emph{Benchmark.} With three firms the state consists of two customer shares. We compute the MPE on a triangular grid of shares, interpolate values between grid points, and let next period's shares equal their expected values. To guarantee that the computation converges, each firm receives a small private payoff shock for each price in each period. The shocks are independent type I extreme value draws, so that prices are chosen with logit probabilities and continuation values include the expected value of the shocks. In the deposit market the scale of the shocks is chosen such that margins without AI agents have a standard deviation of 15 bp, similar to the 21 bp of the policy shocks in \citet{egan2025}. In the three-firm version of the baseline model the shocks are negligible. A finer grid changes the average margins in the deposit market by at most 1 bp.

\emph{Algorithms.} The tabular algorithms observe their own customer share in ten bins, with randomized rounding, their own last price, and the mean of their rivals' last prices. The deep Q-networks observe the shares and last prices of all firms. All other settings are as in Section~\ref{sec:algo}, except that $\nu=400$ in the deposit market.

\emph{The baseline model with three firms.} Table~\ref{tab:three} repeats the main experiment with three firms. At $s=0.5$ about 20\% of customers switch per period, compared with 11\% in the duopoly, so we add the case $s=0.7$, in which 10\% switch.

\begin{table}[!htb]
\centering
\caption{The baseline model with three firms}\label{tab:three}
\footnotesize
\setlength{\tabcolsep}{3.5pt}
\begin{tabular}{@{}lccccccccc@{}}
\toprule
 & \multicolumn{2}{c}{$s=0$} & \multicolumn{2}{c}{$s=0.5$} & \multicolumn{3}{c}{$s=0.7$} & \multicolumn{2}{c}{From $s=0.7$ to 0}\\
\cmidrule(lr){2-3}\cmidrule(lr){4-5}\cmidrule(lr){6-8}\cmidrule(l){9-10}
 & Price & Over- & Price & Over- & Price & Over- & $\le p^S$ & Price & Cons.\\
 & & charge & & charge & & charge & (\%) & (\%) & surplus\\
\midrule
Competition (MPE) & 1.371 & & 1.334 & & 1.439 & & & $-$4.8 & 0.298 \\
Static Nash & 1.371 & & 1.570 & & 1.688 & & & $-$18.8 & 0.513 \\
\addlinespace
Q-learning, $\alpha=0.15$ & 1.522 & 11.1 & 1.477 & 10.8 & 1.490 & 3.5 & 100 & 2.2 & 0.196 \\
 & (0.016) & (1.2) & (0.007) & (0.5) & (0.015) & (1.1) & & (1.5) & (0.020) \\
Q-learning, $\alpha=0.05$ & 1.509 & 10.1 & 1.474 & 10.5 & 1.552 & 7.8 & 100 & $-$2.7 & 0.264 \\
 & (0.016) & (1.2) & (0.011) & (0.8) & (0.010) & (0.7) & & (1.2) & (0.018) \\
Deep Q-learning & 1.431 & 4.4 & & & 1.459 & 1.4 & 100 & $-$1.9 & 0.256 \\
 & (0.010) & (0.7) & & & (0.009) & (0.6) & & (0.9) & (0.013) \\
\bottomrule
\end{tabular}
\begin{minipage}{0.92\textwidth}\footnotesize\smallskip
\emph{Notes:} Parameters as in the baseline with a third identical firm. Overcharges are in percent of the competitive price. 12 sessions per cell for Q-learning and 8 for deep Q-learning; standard errors in parentheses. ``$\le p^S$'' is the share of the sessions with an overcharge at $s=0.7$ in which the price does not exceed the static Nash price.
\end{minipage}
\end{table}

The table supports the main result of the paper. The error of the static benchmark is larger than with two firms. At $s=0.7$ the static Nash price exceeds the competitive price by 17\%, compared with 10\% in the duopoly at $s=0.5$, where customers switch at the same rate. All sessions with an overcharge at $s=0.7$ would pass the static test.

The average overcharge is again lower when customers switch as rarely as in the retail deposit case. It falls from 11.1\% at $s=0$ to 3.5\% at $s=0.7$ with baseline Q-learning and from 4.4\% to 1.4\% with deep Q-learning. With the lower learning rate the decline, from 10.1\% to 7.8\%, is not statistically significant. At $s=0.5$ the overcharge of Q-learning has not yet declined.

The effect of AI agents is weaker than in the duopoly. When switching costs are eliminated, consumers obtain 66\% of the competitive gain with baseline Q-learning, 86\% with deep Q-learning and 89\% with the lower learning rate. The shortfall is statistically significant in the first two cases but not in the third.

\end{document}